\documentclass[11pt]{article}
\usepackage{graphicx} \usepackage{geometry}
\usepackage{blkarray}
\usepackage{xcolor}
\usepackage[
  backend=biber,
  style=alphabetic,
  sorting=nyt,
  url=false,
  maxbibnames=999,
  maxalphanames=3,
  minalphanames=1
]{biblatex}

\usepackage{tikz}
\usetikzlibrary{quantikz2,calligraphy,matrix,calc,decorations.pathreplacing}
\usepackage{subcaption}
\usepackage{complexity}
\usepackage{enumerate}
\usepackage{framed}
\usepackage{xcolor}

\usepackage{subcaption}

\usepackage{amsmath, amssymb, amsthm}
\usepackage{mathtools}
\mathtoolsset{showonlyrefs=true}

\usepackage{physics}
\usepackage{algorithm}
\usepackage{thm-restate}
\makeatletter
\@ifundefined{newcounteralias}{}{\renewcommand{\thmt@autorefsetup}{\@xa\def
      \csname\thmt@envname autorefname\@xa\endcsname
      \@xa{\thmt@thmname}}}
\makeatother

\newtheorem{theorem}{Theorem}[section]
\newtheorem{lemma}[theorem]{Lemma}

\newtheorem{corollary}[theorem]{Corollary}

\theoremstyle{definition}
\newtheorem{definition}[theorem]{Definition}

\usepackage{hyperref}

\usepackage{complexity}
\usepackage{placeins}

\usepackage{tikzsymbols}

\tikzset{
  Dbox/.style={draw=none, path picture={
    \draw[thickness]
      ([shift={(.5\pgflinewidth,-.5\pgflinewidth)}]path picture bounding box.north west) [rounded corners=#1]
      -- ([shift={(-.5\pgflinewidth,-.5\pgflinewidth)}]path picture bounding box.north east)
      -- ([shift={(-.5\pgflinewidth,.5\pgflinewidth)}]path picture bounding box.south east) [sharp corners]
      -- ([shift={(.5\pgflinewidth,.5\pgflinewidth)}]path picture bounding box.south west) -- cycle;}},
  Dbox/.default=0.38cm
}

\newcommand{\cD}{\mathcal{D}}

\newcommand{\Telep}{\mathsf{Telep}}
\newcommand{\Cliff}{\mathsf{Cliff}}
\newcommand{\Pauli}{\mathsf{Pauli}}
\newcommand{\post}{\mathsf{post}}

\newcommand{\ver}{\mathrm{ver}}

\DeclareMathOperator{\supp}{supp}
\DeclareMathOperator{\Span}{span}
\DeclareMathOperator{\Path}{Path}

\newcommand{\Bad}{\mathsf{Bad}}
\newcommand{\Good}{\mathsf{Good}}
\newcommand{\fail}{\mathsf{fail}}

\newcommand{\Heavy}{\mathsf{Heavy}}
\usepackage{authblk}

\author[1,2,3]{Libor Caha}
\author[4]{Xavier Coiteux-Roy}

\affil[1]{\small Department of Computer Science, Graduate School of Information
  Science and Technology, The~University of Tokyo, Japan}
\affil[2]{\small Department of Mathematics, Technical University of Munich, Germany} 
\affil[3]{\small Munich Center for Quantum Science and Technology, Germany}
\affil[4]{\small Institute for Quantum Science and Technology,
  University of Calgary, Canada}
\affil[$\mbox{}$]{\texttt{cahalibor@me.com,}~  \texttt{xavier.coiteuxroy@ucalgary.ca}}

\title{Unconditional quantum advantage at\\ the Razborov--Smolensky frontier}

\begin{document}
\maketitle

\begin{abstract}
Constant-depth quantum circuits can solve relation problems that their classical counterparts provably cannot solve.
Until now, the strongest complexity-theoretic separation for $\QNC^0$-circuits was against $\AC^0$, the class of constant-depth, polynomial-size classical circuits composed of unbounded fan-in AND and OR gates, as well as NOT gates. The classical lower bounds in all demonstrations of that separation rely on random restrictions and switching lemmas.
Here we extend these separations to $\AC^0[p]$, the class obtained by augmenting $\AC^0$ with unbounded fan-in $\MOD_p$ gates. 
In a first result, we give, for each prime $p$, a relation problem that $\QNC^0$-circuits over a fixed finite gate set can solve with probability at least $\frac{99}{100}$, but that cannot be solved by $\AC^0[p]$-circuits with probability at least $\frac{2}{3}$. The validity of a proposed solution can nevertheless be checked in $\AC^0[p]$. 
The classical hardness is proven by deriving a contradiction with  the fundamental lower bound by Razborov--Smolensky that $\MOD_6$ cannot be approximated by $\AC^0[p]$-circuits for any  prime $p$.
In a second result, we apply the polynomial-approximation method behind this lower bound. Using known fault-tolerant techniques, this yields a separation between $\AC^0[2]$ and noisy $2D$-local $\QNC^0$-circuits. 
Since no lower bounds comparable to those of Razborov--Smolensky are known for even slightly stronger models such as $\AC^0[6]$, extending this unconditional quantum advantage to such models will require a breakthrough in classical circuit complexity.
\end{abstract}

\newpage
\tableofcontents

\section{Introduction}

Unconditional quantum advantage can be established by combining a quantum algorithm with a classical lower bound.  Stronger separations rely on lower bounds against increasingly powerful models of classical computation. A natural goal is to push the study of quantum advantage up to the limits of known classical lower bounds.

The first unconditional circuit-complexity separation was demonstrated by Bravyi, Gosset, and K\"onig~\cite{bravyi2018}. They showed for relation problems that $\QNC^0$ is not in $\NC^0$. $\QNC^0$ is the class of constant-depth \emph{quantum} circuits with bounded fan-in gates, while $\NC^0$ is the class of constant-depth \emph{classical} circuits with bounded fan-in gates.
The proof of classical hardness relies on a ``lightcone'' argument which arises from the depth and fan-in restrictions, i.e., each output bit of an $\NC^0$-circuit depends on at most constantly many input bits. 
This $\QNC^0$ vs.\@ $\NC^0$ separation was made fault-tolerant in 3$D$ against local stochastic noise~\cite{bravyi2020quantum}.

Bene Watts, Kothari, Schaeffer, and Tal~\cite{BeneWatts} extended the separation 
to $\AC^0$-circuits.
$\AC^0$ is the class of circuits of constant depth and polynomial size, which allow not only bounded fan-in gates, but also unbounded fan-in AND and OR gates. Since in $\AC^0$ each bit of output can depend on the entire input, the lightcone method cannot be applied. Instead, the authors~\cite{BeneWatts} turned to the switching lemma by H{\aa}stad~\cite{hastad1986almost}, a method to prove lower bounds against $\AC^0$ based on random restrictions~\cite{ajtai1983,furst1984parity}\footnote{The switching lemma was later extended to variants of $\AC^0$ with biased gates~\cite{grewal2025improvedcircuitlowerbounds, de_oliveira_unconditional_2025}.}.
They could show the classical hardness of the quantum-solvable  relation problem ``relaxed parity halving'', whose $\QNC^0$ vs.\@ $\AC^0$ separation was reproduced for other problems such as single-qubit gate teleportation~\cite{telep}. The latter result was made fault-tolerant against local stochastic noise, first in $3D$~\cite{colossal} and later in $2D$~\cite{telep2026unconditionalquantumadvantagenoisy}.
 
$\AC^0[p]$ is defined similarly to $\AC^0$, but the gate set also includes unbounded fan-in $\MOD_p$ gates.
These gates decide whether the Hamming weight of their input is congruent to $0$ modulo $p$, for a given prime $p$. Unlike unbounded fan-in AND gates, unbounded fan-in $\MOD_p$ gates survive random restrictions and the previous methods for lower bounds fail. Various compromises were suggested to work around this limitation: Grier and Schaeffer~\cite{grier2020interactive} demonstrated a separation against $\AC^0[p]$ in the \emph{interactive setting}. The work ~\cite{BeneWatts} introduced a \emph{quantum advice state} to separate $\QNC^0/\mathsf{qpoly}$ from $\AC^0[2]$. Grilo, Kashefi, Markham, and de~Oliveira~\cite{10.1145/3802819} extended this separation with advice against $\AC^0[p]$, and they also separated the stronger circuit model $\QAC^0$ (which allows Toffoli gates with unbounded fan-in) augmented with mid-circuit measurements and classical fan-out from $\AC^0[p]$. Grier, Morris, and Wu~\cite{grier2026mathsfqac0containsmathsftc0with,grier2026robustnessqac0} then obtained a separation between $\QAC^0$ and $\AC^0[p]$.

Despite these promising results, the separation between $\QNC^0$ and $\AC^0[p]$ has remained elusive (in the non-interactive, advice-free setting). This is even more surprising considering the existence of celebrated lower bounds for $\AC^0[p]$: Razborov~\cite{razborov1987lower} and Smolensky~\cite{smolensky1987algebraic} developed in the 1980s a technique based on low-degree polynomial approximations of circuits to prove that $\MOD_m\not\in \AC^0[p]$ whenever $m$ is not a power of the prime $p$. In particular,  $\MOD_6$ is not in $\AC^0[p]$ for any prime~$p$. Finding relation problems that admit constant-depth quantum solutions and for which the Razborov--Smolensky method applies has proven, however, challenging.

Here we present two results establishing separations for non-interactive, advice-free $ \QNC^0 $
at this frontier of classical circuit complexity. 

Both results concern relation problems. A relation problem $\mathcal{R}\subset \mathcal{I} \times \mathcal{O}$ is a computational task associating to each input in the set of instances $\mathcal{I}$ a set of valid outputs from~$\mathcal{O}$.
We oppose quantum upper bounds in the worst case to classical lower bounds in the average case. This combination of worst- and average-case requirements is the strongest.
An algorithm is said to solve a problem $\mathcal{R}$ with \emph{worst-case probability} $\kappa$ if on each input $x \in \mathcal{I}$, it produces output $y$ such that $\Pr[(x,y) \in \mathcal{R}]\ge \kappa$.
(For a quantum algorithm, the probability is taken over its measurement outcomes.)
An algorithm is said to solve a problem with \emph{average success probability} $\eta$, over an input from distribution $\mathcal{D}$ on $\mathcal{I}$, if it produces output $y$ satisfying $\Pr_{x\sim \mathcal{D}}[(x,y) \in \mathcal{R}]\ge \eta$.

The problem in our first result is also efficiently verifiable. We say that a relation problem $\mathcal{R}$ is \emph{verifiable in $\AC^0[p]$}, for a fixed prime $p$, if there exists an $\AC^0[p]$-circuit that, given $(x,y)\in \mathcal{I}\times\mathcal{O}$ as input, outputs $1$ if and only if $(x,y)\in\mathcal{R}$. In contrast with decision problems, relation problems do not have to be solvable in $\AC^0[p]$ to be verifiable in $\AC^0[p]$ for the same $p$.

\enlargethispage{\baselineskip}
Throughout this paper, a $\QNC^0$-circuit acts as follows: it starts with $\poly(n)$ many qubits in the state $\ket{0}$, applies a constant number of layers of gates (from a finite set of one- and two-qubit gates), and produces its output by measuring in the computational basis.
Each layer consists of gates that act on disjoint qubits, and the number of layers is the \emph{depth} of the circuit. We call the circuit \emph{classically controlled} if its layout is independent of the input, each gate depends on a constant number of input bits, and each input bit controls a constant number of gates. We call the circuit \emph{$1D$-local} (\emph{$2D$-local}) if all qubits can be arranged on a line (on a two-dimensional grid) so that every gate acts on nearest-neighbor qubits.

\paragraph{The first result.} We establish an unconditional quantum advantage of $\QNC^0$
over $\AC^0[p]$ for relation problems. Furthermore, our separation exposes a gap between finding and verifying solutions: for certain relation problems that can be solved by $\QNC^0$-circuits, $\AC^0[p]$-circuits cannot reliably find a valid solution but they can efficiently check whether a proposed solution is valid.
\begin{theorem}[{$\QNC^0\not \subseteq \AC^0[p]$} with efficient verification]\label{thm:First}
 For any prime $p$, there exist a set of instances $\mathcal S_n\subset \{0,1\}^n$ and a relation problem $\mathcal R_{p,n}\subset \mathcal S_n\times\{0,1\}^{\poly(n)}$ with the following properties.
    \begin{enumerate}[(i)]
    \item
     $\mathcal R_{p,n}$ can be solved by a classically controlled $\QNC^0$-circuit with a fixed finite gate set (depending on $p$) with probability at least $\frac{99}{100}$ on every instance in $\mathcal S_n$.
     \item There exists a constant $\delta>0$ such that for every $d\ge 1$, and for all sufficiently large $n$, any $\AC^0[p]$-circuit of depth $d$ solving $\mathcal R_{p,n}$ with success probability at least $\frac{2}{3}$ on a uniformly random instance $x\in \mathcal{S}_n$ has size at least $\exp(n^{1/(\delta d)})$.
     \item There is an $\AC^0[p]$-circuit that, given an input--output pair $(x,y) \in \mathcal{S}_n\times \{0,1\}^{\poly (n)}$, accepts if and only if $(x,y)\in \mathcal R_{p,n}$.
     \end{enumerate}
     Moreover, uniform samples from $\mathcal{S}_n$ can be generated by an $\AC^0$-circuit from uniformly random bits.
\end{theorem}

\paragraph{The second result.} We establish a separation between $\AC^0[2]$ circuits and $1D$-local, Clifford $\QNC^0$-circuits. Using known fault-tolerant techniques, this yields a proposal of an
experimentally amenable quantum advantage against $\AC^0[2]$ using geometrically local, noisy, shallow quantum circuits on a two-dimensional nearest-neighbor grid. In contrast, our quantum circuit proving Theorem~\ref{thm:First} is not geometrically local.

To this end, we show that the single-qubit gate-teleportation problem~\cite{telep,colossal} cannot be solved reliably by polynomial-size $\AC^0[2]$-circuits. Since this problem can be solved with certainty by a $1D$-local constant-depth classically controlled Clifford circuit, this establishes quantum advantage in the geometrically local, noiseless setting. Furthermore, to obtain noise resilience, we follow the non-standard fault-tolerance technique of~Ref.~\cite{bravyi2020quantum} and its subsequent application in~\cite{colossal}. Combining our lower bound with the planar fault-tolerance construction of~\cite{telep2026unconditionalquantumadvantagenoisy},
which builds on~\cite{harley2026faulttolerantoneshotentanglementgeneration}, we obtain the result in Theorem~\ref{thm:Second} below.
The theorem holds under the physically motivated, local stochastic noise model~\cite{gottesman2014faulttolerantquantumcomputationconstant}, which allows for spatially and temporally correlated stochastic errors provided that the probability of errors on all qubits of a given set decays exponentially in the size of this set (see~\eqref{eq:plocalstochastic} for the definition).
This model includes i.i.d.\  depolarizing noise as a special case.

\begin{theorem}[{noisy, $ 2D$-local, Clifford $\QNC^0\not \subseteq \AC^0[2]$}]\label{thm:Second}
There exist a threshold $p_{\rm th}>0$, a set of instances $\mathcal S_n\subset \{0,1\}^n$ whose uniform distribution can be sampled in $\AC^0$, a relation problem $\mathcal R_n\subset \mathcal{S}_n\times \{0,1\}^{\poly(n)}$, and a constant $\delta>0$, such that for every $d\ge 1$ and all sufficiently large $n$, the following properties hold.
\begin{enumerate}[(i)]
    \item There exists a $2D$-local, constant-depth polynomial-size, classically controlled Clifford  circuit that, under any local stochastic Pauli noise of strength at most $p_{\rm th}$, solves $\mathcal R_n$ with success probability at least $\frac{99}{100}$ for every instance from $\mathcal S_n$.
    \item Any classical $\AC^0[2]$-circuit of depth $d$ that solves $\mathcal R_n$ with success probability at least~$\frac{9}{10}$ over a uniformly random instance from $\mathcal S_n$ has size at least $\exp(n^{1/(\delta d)})$.
\end{enumerate}
\end{theorem}

\subsection{Preliminaries}

Our two results rely on the work of Razborov and Smolensky~\cite{razborov1987lower,smolensky1987algebraic} in different ways. The classical hardness in our first result follows directly by a reduction from their lower bound for $\MOD_6$, or more specifically, for the remainder modulo $6$. The classical hardness in our second result is obtained by applying their technique directly. Here we recall both in the form we use.

\paragraph{The $\AC^0[p]$ lower bound for the remainder modulo $6$.}
Let $\mathbb Z_m=\mathbb Z/m\mathbb Z$. For $x\in\{0,1\}^n$, we write $r_6(x)\in\mathbb{Z}_6$ for the remainder of the Hamming weight $|x|$ 
modulo $6$.

\noindent
(In circuits, we represent elements of $\mathbb{Z}_m$ by their $\lceil \log_2 m\rceil$-bit binary encodings.)

\begin{lemma}[Razborov--Smolensky~\cite{razborov1987lower,smolensky1987algebraic}]\label{lem:RS}
Let $p$ be prime. There exists
$\delta>0$ such that for all $d\ge 1$, and all sufficiently large $n$, any (possibly nonuniform)  $\AC^0[p]$-circuit $\mathcal C$
of depth $d$ for which
\begin{align}
\Pr_{x\in \{0,1\}^n}[\mathcal C(x)=r_6(x)]
& \ge \frac{2}{3}\ 
\end{align}
over a uniformly random $x\in\{0,1\}^n$ has size at least $\exp({n^{1/(\delta d)}})$.
\end{lemma}

\begin{proof}
The claim is a direct consequence of Smolensky's extension of Razborov's polynomial-approximation method~\cite[Theorem~1 together with Lemma~1, with the corollary to Lemma~3 and with Lemma~5]{smolensky1987algebraic}, which implies the following for any two distinct primes $p$ and~$q$: for sufficiently large $n$, any $\AC^0[p]$-circuit of depth $d$ that computes the Hamming weight modulo $q$ correctly on at least $\frac{2}{3}$ of the inputs in $\{0,1\}^n$ has size at least $\exp(\Omega(n^{1/(2d)}))$.

To obtain Lemma~\ref{lem:RS}, we apply Smolensky's argument with $q\in\{2,3\}$ different from~$p$. Since $q$ divides $6$, the Hamming weight modulo $q$ can be determined from $r_6(x)$ by a circuit of constant depth and constant size. Therefore a circuit that outputs $r_6(x)$ on a $\frac{2}{3}$ fraction of the inputs yields one that computes the Hamming weight modulo $q$ on the same inputs. Absorbing this overhead into $\delta$ yields the lemma.
\end{proof}

\paragraph{The polynomial-approximation method.}
\!\!\!\!\!\!\! For our second result, we use the polynomial-approximation method underlying the Razborov--Smolensky lower bound; see~\cite{Goldreich2023} for a detailed exposition. This method is usually stated for circuits with a single output bit.
Since circuits for relation problems have many output bits, we use the multi-output version stated in Lemma~\ref{lem:polynomialapproximation} below, which approximates all output bits simultaneously. 
It follows from the single-output bit version by a simple union bound over the output bits.

Let $\mathbb{F}_2=\mathbb{Z}/2\mathbb{Z}$ denote the field with two elements. We write $\mathbb{F}_2[x_0,\ldots,x_{n-1}]$ for the polynomial ring in the variables $x_0,\ldots, x_{n-1}$ over $\mathbb{F}_2$.

\begin{lemma}[Multi-output polynomial approximation~\cite{razborov1987lower,smolensky1987algebraic}]\label{lem:polynomialapproximation}
Let $\mathcal C:\{0,1\}^n\to\{0,1\}^m$ be an $\AC^0[2]$-circuit of depth $d$ and size $s$. Let $\cD$ be any distribution on $\{0,1\}^n$. For every integer $\ell\ge 1$, there are polynomials $Q_1,\ldots,Q_m\in\mathbb F_2[x_0,\ldots,x_{n-1}]$, each of which has degree at most $\ell^d$, such that
\begin{align}
    \Pr_{x\sim\cD}\bigl[\big(Q_1(x),\ldots,Q_m(x)\big) = \mathcal C(x)\bigr]
    \ge 1-ms\cdot 2^{-\ell} \ .
\end{align}
\end{lemma}

\section{The first result:  $\QNC^0\not\subseteq\AC^0[p]$}\label{sec:FirstResult}

The separation relies on the \emph{heralded mod-$6$ remainder problem} (Definition~\ref{def:heraldedmod6}). We first show by a reduction from $\MOD_6$ (or more specifically from computing the remainder modulo $ 6$)
that no $\AC^0[p]$-circuit can solve this relation problem. We then give a $\QNC^0$-circuit that solves the problem with bounded error.

We complete our construction in four stages. We first describe a heralding procedure that uses a quantum advice state. That is, 
alongside its answer, the quantum circuit outputs a herald that indicates whether the answer can be trusted. Next we replace the advice state by a randomly shifted version that can be prepared by a quantum circuit in constant depth. Then we amplify the success probability by parallel repetition to obtain the separation.
Finally, we modify the relation problem demonstrating the separation so that its solutions can be verified in $\AC^0[p]$, while preserving the separation.

Before stating the relation, we fix a prime $p$ and introduce
some notation. Recall that $r_6(x)$ denotes the remainder of $|x|$
modulo $6$. For a matrix
$M\in\mathrm{Mat}_{n\times 6}(\mathbb{Z}_p)$ and $j\in\{0,\ldots,5\}$, let $m_j:=\sum_{i=0}^{n-1}M_{i,j}\in\mathbb{Z}_{p}$ denote the sum of its  $j$-th column. We call $M$
\emph{good} if all those six column sums agree modulo $p$, and denote the set of good matrices by
\begin{align}
    \Good_p:=\{M\in \mathrm{Mat}_{n \times 6}(\mathbb{Z}_p) ~:~ m_0=m_1=\ldots = m_5\}\ . \label{eq:Goodp}
\end{align}

\begin{definition}[Heralded mod-$6$ remainder problem]\label{def:heraldedmod6}
Let $p$ be a prime and let $t\ge 1$ be an integer. The relation problem
\begin{align}
\mathcal{R}^t_{p,n}\subset \{0,1\}^n\times\big (\mathbb{Z}_6\times\mathrm{Mat}_{n\times 6}(\mathbb{Z}_p) 
\times \mathbb{Z}_6^{n}  \big )^{\times t}
\end{align}
takes an input $x\in\{0,1\}^n$, asks for $t$ candidates $y_k\in\mathbb{Z}_6$ with heralds $(M_k,r_k)\in \mathrm{Mat}_{n\times 6}(\mathbb{Z}_p)
\times \mathbb{Z}_6^{n} $, and is defined~by
\begin{align}
\Bigl(x,(y_k,M_k,r_k)_{k=0}^{t-1}\Bigr) \in \mathcal{R}^t_{p,n} 
\qquad\iff\qquad 
\Bigl( y_{k}=r_6(x) \text{ for each } k\in H \ \ \text{ and }\ \ H\neq \emptyset \Bigr)\ ,\notag
\end{align}
where $H$ is the set of heralded indices
\begin{align}
H&:=\big\{k\in\{0,\ldots, t-1\} ~:~ \sigma_{r_{k}}({M}_{k})\in\Good_p\big\}\ .
\end{align}
Here $\sigma$ is a fixed $\AC^0$-computable map, defined in~\eqref{eq:sigmar}, that takes $r\in\mathbb{Z}_6^{n}$ and $M\in\mathrm{Mat}_{n\times 6}(\mathbb{Z}_p)$ to the matrix $\sigma_r(M)\in\mathrm{Mat}_{n\times 6}(\mathbb{Z}_p)$ obtained by cyclically shifting each row of $M$ depending on~$r$.
\end{definition}

Computing $r_6$ reduces in $\AC^0[p]$ to solving $\mathcal{R}^t_{p,n}$. 
Indeed, since $\sigma$ is $\AC^0$-computable, an $\AC^0[p]$-circuit can test whether $\sigma_{r_k}(M_k)\in\Good_p$ for each $k\in\{0,\ldots, t-1\}$ by comparing the sums modulo $p$ of its six columns.
It can then select the first heralded index $k$ using an $\AC^0$-circuit and output $y_k$, or $0$ if no heralded index exists. On every valid solution, this output equals $r_6(x)$.
Combining this reduction with the Razborov--Smolensky bound in Lemma~\ref{lem:RS} yields the following theorem after accounting for the overhead of the reduction.

\begin{theorem}[{$\mathcal{R}_{p,n}^t\notin \AC^0[p]$}]\label{thm:firstClassicalLowerbound}
Let $p$ be any prime and $t \ge 1$ be an integer.
Let $\mathcal{R}^t_{p,n}$ be as in Definition~\ref{def:heraldedmod6}.
There is a constant $\delta>0$ 
such that for every $d\ge 1$ and all sufficiently large $n$, any $\AC^0[p]$-circuit $\mathcal C$ of depth $d$ satisfying
\begin{align}
\Pr_{x\in \{0,1\}^n}\Big[\big(x,\mathcal C(x)\big)\in\mathcal{R}^t_{p,n}\Big]
&\ge \frac{2}{3} \ ,
\end{align}
where the probability is taken over a uniformly random $x$,
has size at least $\exp(n^{1/(\delta d)})$. 
\end{theorem}

Theorem~\ref{thm:firstClassicalLowerbound} holds for every choice of the $\AC^0$-computable map $\sigma$ in Definition~\ref{def:heraldedmod6}. Our quantum circuit, in contrast, solves the problem for one specific $\sigma$, which we construct in Lemma~\ref{lem:qcircuitnoadvice}.

\subsection{Heralded remainder modulo $6$ with quantum advice}\label{sec:withadvice}

Here we construct a quantum circuit that, given an initial quantum advice state, heralds the remainder $r_6(x)$ with a constant probability. Our construction builds upon the work~\cite{10.1145/3802819} on qudit Fourier transforms in constant-depth circuits. The core mechanism is that we use local operations to encode the remainder modulo~$6$ in the relative phases of a multipartite GHZ-like state. We then ``erase'' the information in all but one register by measuring in the qudit Fourier basis. Conditioned on a favorable measurement result, the remainder is encoded exactly in the remaining register.

\begin{lemma}[Heralding the mod-$6$ remainder in $\QNC^0$ with quantum advice]\label{lem:heraldingwithadvice}
For every prime $p$, there is a $\QNC^0/\mathsf{qpoly}$-circuit with a fixed finite gate set (depending on $p$) that, on every input $x\in\{0,1\}^n$, outputs a candidate remainder $y\in\mathbb{Z}_6$ together with a matrix $M\in\mathrm{Mat}_{n\times 6}(\mathbb{Z}_p)$ such that
\begin{align}
    \Pr[M\in \Good_p] 
& = p^{-5} \label{eq:MinGood}
\end{align}
and
\begin{align}
    \Pr[y=r_6(x)\mid M\in \Good_p] 
& = 1\ . \label{eq:yr6MinGood}
\end{align}
\end{lemma}
\begin{proof}
We construct the circuit illustrated in Figure~\ref{fig:quantum_advice}
and verify the claimed properties.

\begin{figure}[htbp]
\centering
\vspace*{0.3cm}
\newcommand{\regwire}[2]{\qwbundle{} \arrow[l,phantom,"\scriptstyle #2"{below=2pt}] \arrow[r,phantom,"#1"{above}]}
\newcommand{\Zgate}[1]{\gate[][1.65cm][0.76cm]{\widetilde{Z}^{#1}}}
\newcommand{\outwire}[1]{\setwiretype{n} \wire[l][1]{c} #1}
\begin{quantikz}[column sep=0.4cm, row sep={1cm,between origins}, wire types={q,q,n,q},
                 /tikz/meterD/.append style={minimum width=1.8cm, minimum height=0.76cm},
                 /tikz/column 6/.append style={anchor=west, inner xsep=3pt},
                 /tikz/column 8/.append style={anchor=west}]
\lstick[4]{$\lvert\Psi_n\rangle$}
&[0.15cm] \regwire{R}{6}&[0.7cm]&[-0.05cm]&[0.2cm] \meterD{\mathcal{F}_6}&[0.25cm] \outwire{y} \\
& \regwire{A_0}{6}&& \Zgate{x_0}& \meterD{\mathcal{F}_p^{\otimes 6}}& \outwire{M_{0,0}}&[-0.3cm] \cdots&[0.1cm] M_{0,5} \\[-0.3cm]
& \arrow[r,phantom,"\vdots"]&& \vdots& \vdots& \quad \vdots&& \quad\vdots \\[-0.1cm]
& \regwire{A_{n-1}}{6}&& \Zgate{x_{n-1}}& \meterD{\mathcal{F}_p^{\otimes 6}}& \outwire{M_{n-1,0}}& \cdots     & M_{n-1,5}
\end{quantikz}
\vspace*{0.3cm}

\caption{The starting point of our separation is this quantum circuit with quantum advice $\ket{\Psi_n}$ (we remove the advice in the next section). Each register is composed of six qubits and holds an element of $\mathbb{Z}_6$ in unary encoding.
Measuring the reference register $R$ in the unary encoding of the $6$-Fourier basis $\mathcal{F}_6$ gives 
the candidate $y$ for the mod-$6$ remainder. Measuring each individual qubit of each ancilla register in the $p$-Fourier basis $\mathcal{F}_p$ gives the uniformly random heralding matrix $M$ (note that implementing this high-dimensional measurement on qubits requires some padding, which is omitted here).
When the sums of each column of $M$ are equal modulo $p$, we are guaranteed that $y=r_6(x)$. This happens with probability $p^{-5}$.}
\label{fig:quantum_advice}
\end{figure}
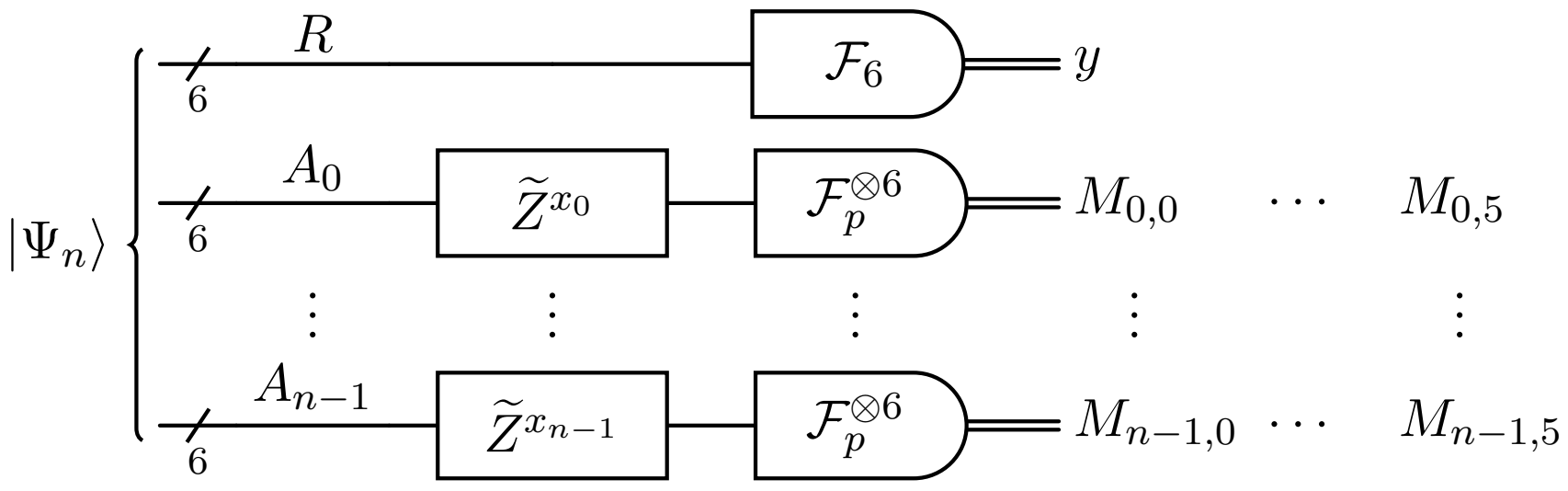

\paragraph{The quantum advice state.}
The circuit begins with a quantum advice state on \mbox{$6(n+1)$} qubits. We split them into blocks of six. The first block forms the reference register $R$, while the $n$ remaining blocks $A_0,\ldots,A_{n-1}$ together form the ancilla register $A$. Each block holds an element of $\mathbb{Z}_6$  in unary encoding, i.e., $0\mapsto 100000$, $1\mapsto 010000$, etc.
For $j\in \{0,\ldots,5\}$, let $e_j\in\{0,1\}^6$ be the standard unit vector with its $1$ in position $j$. We use $\ket{e_j}$ to denote the corresponding computational basis state.
We write $\mathcal H_6:=\Span\{\ket{e_0},\ldots,\ket{e_5}\} \subset(\mathbb{C}^2)^{\otimes 6} $ for the six-dimensional subspace of a six-qubit register spanned by these states.
The advice state is
\begin{align}
\qquad \ket{\Psi_n}_{RA}
&:=\frac{1}{\sqrt6}\sum_{j=0}^{5}\ket{e_j}_R\otimes \left(\ket{e_j}^{\otimes n}\right)_{A} \quad \in \mathcal{H}_6^{\otimes (n+1)} \ . \label{eq:advicestate}
\end{align}

Starting from the advice state $\Psi_n$, the circuit applies phase gates to the ancilla registers, controlled by the input bits. It then measures the ancilla registers in the $p$-Fourier basis and the reference register in the $6$-Fourier basis. We describe these three steps in turn.

\paragraph{Encoding the remainder modulo $6$ in the phase.}
Let $\omega:= e^{2\pi i/6}$ be a primitive sixth root of unity. We define the phase operator
\begin{align}
\widetilde{Z}
&:=\bigotimes_{j=0}^5\begin{pmatrix}
1&0\\
0&\omega^j
\end{pmatrix}\ .\label{eq:tildeZ}
\end{align}
For each $j\in \mathbb{Z}_6$, we have
\begin{align}
\widetilde{Z}\ket{e_j}=\omega^j\ket{e_j}\ .
\end{align}

We encode the remainder $r_6(x)=|x|\bmod{6}$ in the phase of $\Psi_{n}$ by applying $\widetilde{Z}$ to each of the registers $A_i$, conditioned on the corresponding input bit $x_i$. This yields
\begin{align}
\ket{\Phi_x}_{RA}&=\left(I_{R}\otimes \widetilde{Z}^{x_0}_{A_0}\otimes \dots \otimes \widetilde{Z}^{x_{n-1}}_{A_{n-1}}\right)\ket{\Psi_{n}}\\
&=\frac{1}{\sqrt6}\sum_{j=0}^5 \omega^{j\cdot |x|}\ket{e_j}^{\otimes (n+1)}\\
&=\frac{1}{\sqrt6}\sum_{j=0}^5 \omega^{j\cdot r_6(x)}\ket{e_j}^{\otimes (n+1)}
\ . \label{eq:Phix}
\end{align}

\paragraph{Measuring the ancilla register in the $p$-Fourier basis.}

Let $\{\ket{b}\}_{b\in\mathbb{Z}_p}\subset\mathbb{C}^p$ denote the computational basis of a qudit of dimension~$p$.
\enlargethispage{0.5\baselineskip}
For each $a\in\mathbb{Z}_p$, the corresponding $p$-Fourier
basis vector is
\begin{align}
\ket{\widehat a}
&:=\frac{1}{\sqrt p}\sum_{b=0}^{p-1} \omega_p^{a\cdot b}\ket b \quad \in\mathbb{C}^p \ ,\label{eq:pFourier}
\end{align}
where $\omega_p=e^{2\pi i /p}$ is a primitive $p$-th root of unity.
\newpage

We apply the measurement in the $p$-Fourier basis to qubits, each of which we regard as the subspace $\Span\{\ket{0},\ket{1}\}\subset\mathbb{C}^p$. Specifically, we measure each qubit of the registers $A_0,\ldots,A_{n-1}$ in the state $\Phi_x$ 
(each padded with the appropriate number of $\ket{0}$ states).
We record these measurement results in the matrix $M\in\mathrm{Mat}_{n \times 6}(\mathbb{Z}_p)$, where the entry $M_{i,j}$ corresponds to the measurement outcome of the $j$-th qubit  of the register $A_i$.
Since $\braket{\widehat a}{b}=\omega_p^{-a\cdot b}/\sqrt p$ for all $a,b\in\mathbb{Z}_p$,
the matrix $M$ is uniformly random and induces six phases $e^{-m_j \cdot 2\pi i /p}$ on the state of the register~$R$, with $m_j$ the sums modulo $p$ of each column,
\begin{align}
\ket{\Phi_{x|M}}_R
&=\frac{1}{\sqrt6}\sum_{j=0}^5 e^{-m_j \cdot 2\pi i /p}\cdot \omega^{j\cdot r_6(x)}\ket{e_j} \ .
\end{align}
Since $M$ is uniformly random, its six column sums $m_0,\ldots,m_5$ are independent and uniformly distributed on $\mathbb{Z}_p$. By~\eqref{eq:Goodp}, we have $M\in\Good_p$ exactly when $m_1,\ldots,m_5$ are all equal to $m_0$, which happens with probability $p^{-5}$. This proves~\eqref{eq:MinGood}.

If $M\in\Good_p$, all the phases $e^{-m_j \cdot 2\pi i /p}$ are equal: they thus become an irrelevant global phase and can be ignored.
The state of the reference register $R$ conditioned on $M\in\Good_p$ is, up to a global phase,
\begin{align}
\ket{\Phi_{x|M\in {\Good_p}}}_R
&\propto \frac{1}{\sqrt{6}}\sum_{j=0}^5 \omega^{j\cdot r_6(x)}\ket{e_j}\ . \label{eq:referenceMgood}
\end{align}

\paragraph{Measuring the reference register in the encoded $6$-Fourier basis.}
The state of $R$ lies in the subspace $\mathcal H_6$. We jointly measure the six qubits of $R$ in the $6$-Fourier basis of this subspace and denote the outcome by $y\in\mathbb{Z}_6$. For each $k\in\mathbb{Z}_6$, the
corresponding basis vector is
\begin{align} 
    \ket{\widehat{e_k}}
    &=\frac{1}{\sqrt{6}}\sum_{j=0}^{5} \omega^{j\cdot k} \ket{e_j} \quad \in \mathcal{H}_6\ .
\end{align}

Using~\eqref{eq:referenceMgood}, the state of register $R$ conditioned on $M\in \Good_p$ is, up to a global phase, the Fourier-basis vector $\ket{\widehat{e_k}}$ with $k=r_6(x)$. The measurement therefore returns the outcome $y=r_6(x)$ with certainty. This proves~\eqref{eq:yr6MinGood}.

\paragraph{Implementation with a fixed finite gate set.}
Given the advice state, the circuit illustrated in Figure~\ref{fig:quantum_advice} consists of three components: the classically controlled phase gates~$\widetilde Z$, the $p$-Fourier measurements of the qubits of the ancilla register~$A$, and the $6$-Fourier measurement of the reference register~$R$ in unary encoding.
For the $p$-Fourier measurements, each qubit of~$A$ is padded with $\lceil\log_2 p\rceil-1$ qubits in the state~$\ket{0}$, and the vectors~\eqref{eq:pFourier} are understood as states on the resulting $\lceil\log_2 p\rceil$ qubits via the binary encoding of $b\in\mathbb{Z}_p$.
We can implement each of the two types of measurement by applying the corresponding inverse Fourier transform (for the register~$R$, composed with a conversion from unary to binary encoding) followed by computational-basis measurements. Those transforms are implemented by unitaries whose action on the orthogonal complements of the relevant subspaces is arbitrary. All unitaries in the circuit act on a constant number of qubits and do not depend on~$n$, so they form a fixed finite gate set that depends only on~$p$ (and each of them can be decomposed exactly into a constant number of one- and two-qubit gates).
The measurements on registers $A$ and $R$ can be performed simultaneously.
The resulting circuit has constant depth.
\end{proof}

\subsection{Removing the quantum advice}
The previous circuit relies on a quantum advice state generalizing both the GHZ and W states. Following~\cite{BeneWatts}, we replace this advice state by a randomly shifted variant that can be prepared in constant depth, and we output the description of the shifts as part of the herald. We obtain the following lemma.

\begin{lemma}[Heralding the mod-$6$ remainder in $\QNC^0$]\label{lem:qcircuitnoadvice}
For every prime $p$, there is a $\QNC^0$ quantum circuit with a fixed finite gate set (depending on $p$) that outputs a candidate $y\in\mathbb{Z}_6$, a string $r\in\mathbb{Z}_6^{n}$, and a matrix ${M}\in\mathrm{Mat}_{n\times 6}(\mathbb{Z}_p)$ such that for every input $x\in\{0,1\}^n$,
\begin{align}
    \Pr[\sigma_r(M)\in \Good_p] & = p^{-5} \label{eq:sigmarMinGood}
\end{align}
and
\begin{align}
    \Pr[y=r_6(x)\mid \sigma_r(M)\in \Good_p] & = 1\ , \label{eq:yr6condsigmarMinGood}
\end{align}
where $(r,M) \mapsto \sigma_r(M)$ is a suitable $\AC^0$-computable map, independent of $x$, which cyclically shifts the elements of each row of $M$ depending on the random string $r$ (see~\eqref{eq:sigmar}).
\end{lemma}

In the remainder of this section, we prove this claim. We first prepare a randomly shifted variant of the advice state $\Psi_n$ from~\eqref{eq:advicestate}. We then apply the same controlled-phase gates and perform the same Fourier measurements used in the construction proving Lemma~\ref{lem:heraldingwithadvice}.

\paragraph{Initial state preparation.}
Let $T=(V,E)$ be a balanced binary tree with $n+1$ vertices labeled $V=\{R,A_0,\ldots, A_{n-1}\}$, with $R$ the root vertex. The edges $E\subset V\times V$ are oriented away from the root: $(u,v)\in E$ means that $u$ is the parent of $v$. We associate a six-qubit register with each vertex from $V$ and initialize each register in the six-qubit $W$ state:
\begin{align}
    \ket{W_6}=\frac{1}{\sqrt6}\sum_{j=0}^{5}\ket{e_j} \quad \in \mathcal H_6\ ,
\end{align}
with $\ket{e_j}$ and $\mathcal H_6$ as in Section~\ref{sec:withadvice}.

For each edge $e \in E$, we measure the difference modulo $6$ between the values encoded in the computational basis of  its endpoint registers. This is a projective measurement on $\mathcal H_6\otimes\mathcal H_6$ with projectors
\begin{align}
    \Pi_{r_{e}} 
&= \sum_{\substack{j,k \in \mathbb{Z}_6\\k-j\equiv r_e\pmod6}}\!\!\!\ketbra{e_j,e_k}
    \qquad \text{ for } r_e \in \mathbb{Z}_6 \ , \label{eq:PIe}
\end{align}
where the first tensor factor corresponds to the parent and the second to the child of the edge~$e$.
The outcomes $r_e$ for~$e \in E$ form a random string $r\in \mathbb{Z}_6^{n}$, which the circuit outputs.

A rooted binary tree is $3$-edge colorable. 
All measurements on edges of the same color act on disjoint registers. Therefore, all measurements can be performed in three rounds and hence in constant depth.

\paragraph{Resulting state.}

For each $i\in\{0,\ldots, n-1\}$, we define the shift $s_i:\mathbb{Z}_6^{n}\to\mathbb{Z}_6$ by
\begin{align}
    s_i(r)&=\!\!\!\sum_{e\in \Path(R,A_i)} \!\!\!r_e \ ,
\end{align}
where $\Path(R,A_i)$ denotes the path from the root $R$ to vertex $A_i$.
Conditioned on the measurement outcome $r$, the
registers $R,A$ are in the cyclically shifted state
 \begin{align}
    \ket{\Psi_{n|r}}_{RA}
    &:=
    \frac{1}{\sqrt{6}}\sum_{j=0}^5 \ket{e_j}_R \otimes\bigotimes_{i=0}^{n-1} \ket{e_{j+s_i(r)}}_{A_i} \ . \label{eq:poormanscat}
\end{align}
Therefore, this randomly shifted variant of $\Psi_n$ can be prepared in $\QNC^0$, unlike $\Psi_n$ itself.

The shifts $s_i(r)$ can be computed by an $\AC^0$-circuit. This follows from Lemma~\ref{lem:lookuptable} below and the fact that a balanced binary tree has depth $O(\log n)$.

\begin{lemma}[Look-up table lemma]\label{lem:lookuptable}
Any Boolean function $f:\{0,1\}^n\rightarrow \{0,1\}$ can be implemented by a nonuniform $\AC^0$-circuit of depth~$3$ and exponential size $O(2^n)$.
\end{lemma}
\begin{proof}
Nonuniformity allows us to encode the truth-table of the function $f:\{0,1\}^n\rightarrow \{0,1\}$ as a DNF formula. This results in a nonuniform $\AC^0$-circuit of depth~$3$ and of size at most $n+2^n+1=O(2^n)$. Here we also accounted for the NOT gates.
\end{proof}

\paragraph{Phase encoding and Fourier measurements.}
The rest of the circuit follows Section~\ref{sec:withadvice}.
Given an input $x\in\{0,1\}^n$, we first encode its remainder modulo $6$ into the phase of $\Psi_{n\mid r}$ by applying $\widetilde Z$ to the ancilla registers conditioned on their respective input bits, see~\eqref{eq:tildeZ}. This yields 
\begin{align}
    \ket{\Phi_{x|r}}_{RA}
&= \Big(I_R\otimes \bigotimes_{i=0}^{n-1}\widetilde Z_{A_i}^{x_i}\Big) \ket{\Psi_{n|r}}_{RA}\\
&= \frac{\omega^{\sum_{i=0}^{n-1}x_i s_i(r)}}{\sqrt{6}} 
    \sum_{j=0}^{5}\omega^{j|x|} \ket{e_j}_R \otimes \bigotimes_{i=0}^{n-1}\ket{e_{j+s_i(r)}}_{A_i}\\ 
&\propto  \frac{1}{\sqrt6} \sum_{j=0}^{5}\omega^{j|x|} \ket{e_j}_R \otimes \bigotimes_{i=0}^{n-1}\ket{e_{j+s_i(r)}}_{A_i} \ ,
\end{align}
where, in the last line, we have omitted the irrelevant global phase. We subsequently measure the ancillas in the $p$-Fourier basis and the reference register in the $6$-Fourier basis. The ancilla measurements produce a matrix $M\in \mathrm{Mat}_{n\times 6}(\mathbb{Z}_p)$. Its corresponding row-shifted matrix reads
\begin{align}
[\sigma_r(M)]_{i,j}={M}_{i,j+s_i(r)}\ , \label{eq:sigmar}
\end{align}
where the column indices are taken modulo $6$. Since the shifts $s_i(r)$ can be computed by an $\AC^0$-circuit and each entry of $\sigma_r(M)$ depends only on $s_i(r)$ and on row~$i$ of~$M$ (which has six entries from $\mathbb{Z}_p$), the map $(r,M)\mapsto\sigma_r(M)$ is $\AC^0$-computable.

For each $j\in \mathbb{Z}_6$, we define the sum of the $j$-th column of $\sigma_r(M)$ by
\begin{align}
\widetilde{m}_j:=\sum_{i=0}^{n-1} [\sigma_r(M)]_{i,j} \quad \in \mathbb{Z}_{p} \ .
\end{align}
Up to a global phase, the state in the reference register depends on $r$ and $M$ only through $\sigma_r(M)$. We have
\begin{align}
    \ket{\Phi_{x\mid \sigma_r(M)}}_R
&\propto \frac{1}{\sqrt6}\sum_{j=0}^{5}
    e^{-\widetilde{m}_j\cdot 2\pi i/p}
    \omega^{j \cdot r_6(x)}\ket{e_j} \ .
\end{align}
As in the proof of Lemma~\ref{lem:heraldingwithadvice}, the matrix $M$ is, 
for any fixed $r$, uniformly random. Since $\sigma_r$ only permutes the entries within each row, $\sigma_r(M)$ is also uniformly random. Thus $\Pr[\sigma_r(M)\in\Good_p]=p^{-5}$, which proves~\eqref{eq:sigmarMinGood}.

The state of the reference register conditioned on $\sigma_r(M)\in\Good_p$ reads
\begin{align}
    \ket{\Phi_{x\mid \sigma_r(M)\in\Good_p}}_R 
&\propto \frac{1}{\sqrt6}\sum_{j=0}^{5}
    \omega^{j \cdot r_6(x)}\ket{e_j} \ .
\end{align}
Up to a global phase, this is precisely the state of the reference register in~\eqref{eq:referenceMgood} of the circuit that used an initial advice state. Measuring $R$ in the $6$-Fourier basis therefore returns the outcome $y=r_6(x)$
with certainty:
\begin{align}
    \Pr[y=r_6(x)\mid \sigma_r(M)\in \Good_p] = 1 \ .
\end{align}
This is~\eqref{eq:yr6condsigmarMinGood}.

\paragraph{Implementation with a fixed finite gate set.}
The implementation is analogous to that in the proof of Lemma~\ref{lem:heraldingwithadvice}. The only new part is the preparation of the initial state, which consists of preparing $\ket{W_6}$ in each of the registers $R,A_0,\ldots, A_{n-1}$ by a fixed six-qubit unitary and then performing the measurements~\eqref{eq:PIe}. Each measurement is implemented by a fixed unitary that computes the outcome into three additional qubits, which are then measured in the computational basis (at the end of the circuit). Collectively, these outcomes form the classical string~$r$, which is part of the output.
The resulting circuit again has constant depth and uses a fixed finite gate set for each~$p$ (and each of these unitaries can again be decomposed exactly into a constant number of one- and two-qubit gates).

\medskip
This completes the proof of Lemma~\ref{lem:qcircuitnoadvice}.

\subsection{Quantum upper bound}

\begin{theorem}[$\mathcal{R}_{p,n}^t\in \QNC^0$ with bounded error]\label{thm:quantumupperbound}
For every prime $p$, there exist a constant integer $t\ge 1$ (depending on $p$) and a $\QNC^0$-circuit $\mathcal{Q}$ with a fixed finite gate set (depending on~$p$) such that, for every $x\in\{0,1\}^n$,
\begin{align}
    \Pr[(x, \mathcal Q(x))\in\mathcal R_{p,n}^t  ] 
    &\geq \frac{99}{100}\ .
\end{align}
\end{theorem}
\begin{proof}
We set $t=5p^5$ and construct $\mathcal Q$ from $t$ independent copies of the circuit from Lemma~\ref{lem:qcircuitnoadvice}, running in parallel on the same input~$x$. Since $p$ is fixed, $t$ is a constant independent of $n$, and each input bit serves as a classical control of constantly many unitaries. Thus $\mathcal Q$ is a $\QNC^0$-circuit, which by Lemma~\ref{lem:qcircuitnoadvice} has a fixed finite gate set (depending on $p$). It outputs $t$ triplets $(y_k,M_k,r_k)$ indexed by $k\in\{0,\ldots,t-1\}$.

By Lemma~\ref{lem:qcircuitnoadvice}, each of the $t $ candidates $y_k$ is heralded with probability $p^{-5}$, and every heralded candidate is correct. Hence $(x,\mathcal Q(x))\in\mathcal R_{p,n}^t$ if at least one trial is heralded. By independence, for every $x\in\{0,1\}^n$,
\begin{align}
\Pr\bigl[(x,\mathcal Q(x))\in\mathcal R_{p,n}^t \bigr]
&\ge 1-(1-p^{-5})^t
\ge 1-e^{-t/p^5}
\ge \frac{99}{100}\ , 
\end{align}
where we used $1-a\le e^{-a}$ for all $a\in\mathbb{R}$.
\end{proof}

\subsection{Efficient verification}\label{sec:ver}

Verifying a proposed solution to the heralded problem in Theorem~\ref{thm:quantumupperbound} is as hard as computing the remainder modulo~$6$. However, given multiple copies of the input string, we can lift the problem to one whose solutions can be verified in $\AC^0[p]$, while preserving its hardness against $\AC^0[p]$.
The relation presented here asks for an output that encodes the remainder of each prefix of the input bit string. From one prefix to the next, the remainder thus changes only by the newly included bit. This property, which we call the \emph{staircase condition} (see~\eqref{eq:staircase}), can be checked locally.

For a bit string $x\in \{0,1\}^n$, we write its \emph{padded prefixes} as
$x_{\le i}:=x_0\cdots x_{i}0^{n-i-1}$ for $i\in\{0,\ldots, n-1\}$.

\begin{definition}[Verifiable relation]\label{def:verifiableRel}
Let $m(n)=\poly(n)$ and let 
\begin{align}
\post:\{0,1\}^n\times\{0,1\}^{m(n)}\to\mathbb Z_6
\end{align}
be a fixed postprocessing map.
The relation problem
\begin{align}
\mathcal{R}_n^{\ver}\subset \{0,1\}^n  \times \big(\{0,1\}^{m(n)}\big)^n
\end{align}
is defined as follows. Given the input $x\in\{0,1\}^n$, the task is to output a string $y = (y_0,\ldots, y_{n-1})\in (\{0,1\}^{m(n)})^n$ such that, for each $i\in\{0,\ldots, n-1\}$,
$\post(x_{\le i},y_i)$ is the remainder of the padded prefix~$x_{\le i}$. That is
\begin{align}
     (x,y) \in \mathcal{R}_n^\ver
     \qquad \iff \qquad 
     \Big(\text{For all } i\in\{0,\ldots,n-1\},\  \ \post(x_{\le i}, y_i)=r_6(x_{\le i}) \Big ) \ . \label{eq:verrelation}
\end{align}
\end{definition}

Our construction applies to any quantum circuit that, together with $\AC^0[p]$ postprocessing, outputs the remainder modulo~$6$ with high probability. We thus prove the following lift.

\begin{lemma}[{$\AC^0[p]$-verifiability lift}]\label{lem:AC0pverification}
Let $p$ be a prime. Suppose there are a $\QNC^0$-circuit~$\mathcal{Q}$ with $n$ input bits
and $m(n)=\poly(n)$ output bits, and an $\AC^0[p]$ postprocessing map $\post:\{0,1\}^n\times\{0,1\}^{m(n)}\to\mathbb Z_6$, such that, for every $x\in\{0,1\}^n$,
\begin{align}
\Pr[\post(x,\mathcal{Q}(x))=r_6(x)]
&\ge \frac{99}{100} \ . \label{eq:verassumption}
\end{align}
Then there exist $m'(n)=\poly(n)$ and a map $\post':\{0,1\}^n\times\{0,1\}^{m'(n)}\to\mathbb Z_6$ computable in $\AC^0[p]$ such that the relation problem $\mathcal R_n^\ver \subset \{0,1\}^n \times \big(\{0,1\}^{m'(n)} \big)^n$ from Definition~\ref{def:verifiableRel} for the map~$\post'$ has the following properties.
\begin{enumerate}[(i)]
    \item There is a classically controlled $\QNC^0$-circuit $\mathcal Q'$, in which each input bit can control polynomially many gates (i.e., a $\QNC^0\circ\NC^0$-circuit),
that solves $\mathcal R_n^\ver$ with probability at least $\frac{99}{100}$ on every input $x\in\{0,1\}^n$.
    If $\mathcal Q$ uses a fixed finite gate set, then so does~$\mathcal Q'$.\label{it:verone}
    \item There exists a constant $\delta>0$ such that for every $d\ge 1$ and all sufficiently large $n$, any $\AC^0[p]$-circuit of depth $d$ solving $\mathcal{R}_n^\ver$ with success probability at least  $\frac{2}{3}$ on a uniformly random input drawn from $\{0,1\}^n$ has size at least $\exp({n}^{1/(\delta d)})$.\label{it:vertwo}
    \item There is an $\AC^0[p]$ verifier for $\mathcal{R}_n^\ver$, i.e., an $\AC^0[p]$-circuit that, 
given a candidate input--output solution $(x,y)\in \{0,1\}^n\times (\{0,1\}^{m'(n)})^n$,
    accepts if and only if $(x,y)\in\mathcal{R}_n^\ver$.\label{it:verthree}
\end{enumerate}
\end{lemma}
Furthermore, the need for an input bit to control polynomially many gates in Claim~\eqref{it:verone} of this lemma can be removed by supplying the circuit with sufficiently many copies of the input.
(The polynomial input-length overhead is absorbed into the constant $\delta$ of Claim~\eqref{it:vertwo}, and padding with zeros extends the claims to all sufficiently large input lengths.)

\begin{corollary}\label{cor:AC0pver}
In the setting of Lemma~\ref{lem:AC0pverification}, let $N=\poly(n)$ be the largest number of gates of $\mathcal Q'$ that are controlled by a single input bit.
Let 
\begin{align}
\widetilde{\mathcal R}_n^\ver
&:=\{(x^{N},y) ~:~ (x,y)\in\mathcal R_n^\ver\}    
\end{align}
be the same relation problem as $\mathcal R_n^\ver$ on the set of instances $\mathcal S_n^\ver:=\{x^{N} ~:~ x\in\{0,1\}^n\}$, in which the input is repeated $N$ times.

Then Claims~\eqref{it:verone}-\eqref{it:verthree} of Lemma~\ref{lem:AC0pverification} hold for $\widetilde{\mathcal R}_n^\ver$, where the quantum circuit in Claim~\eqref{it:verone} is a $\QNC^0$-circuit in which each input bit controls constantly many gates, and the input in Claim~\eqref{it:vertwo} is drawn uniformly at random from $\mathcal S_n^\ver$.
\end{corollary}

\begin{proof}[Proof of Lemma~\ref{lem:AC0pverification}]
We first define the postprocessing map $\post'$.
By Definition~\ref{def:verifiableRel}, an output is valid for
$\mathcal R_n^\ver$ if and only if postprocessing yields the correct remainder modulo $6$ for each of the $n$ prefixes of the input. To achieve this with bounded error, we amplify the success probability by parallel repetition and by taking a majority vote.
We set the number of repetitions to $\tau := \lceil \log_2 (100 n)\rceil$ and let $m'(n):=\tau\, m(n)$. We define the map $\post':\{0,1\}^{n}\times \{0,1\}^{m'(n)} \to \mathbb{Z}_6$, for all $x\in\{0,1\}^n$ and $y^{(0)},\ldots,y^{(\tau-1)}\in\{0,1\}^{m(n)}$, by
\begin{align}
    \post' (x, (y^{(0)},\ldots, y^{(\tau-1)})) 
    & := \mathsf{MAJ}(\post(x,y^{(0)}),\ldots,\post(x,y^{(\tau-1)})) \ ,
\end{align}
where $\mathsf{MAJ}$  returns the strict majority value, i.e., the value that occurs strictly more than $\tau/2$ times, or $0$ if none exists. The map $\post'$ can be computed in $\AC^0[p]$. Indeed, the $\tau$ copies of $\post$ can be computed in parallel in $\AC^0[p]$. The subsequent strict majority takes $\tau$ values in $\mathbb{Z}_6$ encoded using $O(\log n)$ bits, and is thus computable in $\AC^0$ by Lemma~\ref{lem:lookuptable}.

To prove Claim~\eqref{it:verone}, we construct a circuit $\mathcal Q'$ by running $n \tau$ independent copies of $\mathcal Q$ in parallel, one for each prefix $i\in\{0,\ldots,n-1\}$ and each repetition $j\in\{0,\ldots,\tau-1\}$. On input $x\in\{0,1\}^n$, the copy indexed by $(i,j)$ receives the first $i+1$ bits $x_0,\ldots,x_i$ of $x$, with its remaining $n-i-1$ input bits set to~$0$. It therefore runs on the padded prefix $x_{\le i}$ and produces an output $y_i^{(j)}$. For each $i\in \{0,\ldots, n-1\}$, let 
\begin{align}
    r'_i
    &:=\post'\big(x_{\le i},(y_i^{(0)},\ldots,y_i^{(\tau-1)})\big) \ .
\end{align}
The amplified value $r_i'$ can be incorrect only if at least $\tau/2$ of the $ \tau$ values $\post(x_{\le i},y_i^{(j)})$ differ from $r_6(x_{\le i})$.
By~\eqref{eq:verassumption} applied to the input $x_{\le i}$, independence, and a union bound, we have, for every $x\in\{0,1\}^n$ and every $i\in\{0,\ldots,n-1\}$, that
\begin{align}
    \Pr[r_i'\not = r_{6}(x_{\le i})] 
    &\le 2^{\tau}\Big(\frac{1}{100}\Big)^{\tau/2}
    = 5^{-\tau} \le 2^{-\tau } \le \frac{1}{100 n} \ ,
\end{align}
where the probability is taken over the measurement outcomes of the independent runs of the circuit $\mathcal Q$.
By a union bound over the $n$ prefixes, we have $r'_i=r_6(x_{\le i})$ for all $i$ with probability at least $1-n/(100n)=\frac{99}{100}$. Conditioned on this event, the output of $\mathcal Q'$ is valid for $\mathcal R_n^\ver$ by Definition~\ref{def:verifiableRel}. Therefore, $\mathcal Q'$ solves $\mathcal R_n^\ver$ with success probability at least $\frac{99}{100} $ on every input. Since $\mathcal Q'$ is composed of parallel runs of $\mathcal Q$, it has the same depth and uses the same gate set. Furthermore, each input bit of $x$ is used by at most $ n\tau $ copies of $\mathcal Q$ and thus controls $ O(n\tau)=\poly(n)$ gates of $\mathcal Q'$.

To prove Claim~\eqref{it:vertwo}, we give an $\AC^0[p]$ reduction from $r_6$ to $\mathcal R_n^\ver$.
Let $\mathcal C$ be an $\AC^0[p]$-circuit of depth $d$
and size $s$ that solves $\mathcal R_n^\ver$ with probability at least $\frac{2}{3}$ over a uniformly random input $x\in\{0,1\}^n$. On input $x$, the circuit $\mathcal C$ outputs $y=(y_0,\ldots, y_{n-1})$, one block for each prefix.
The last padded prefix is the input itself, $x_{\le n-1}=x$.
By Definition~\ref{def:verifiableRel}, every valid pair $ (x,y)\in\mathcal R_n^\ver$ thus satisfies $\post'(x,y_{n-1})=r_6(x) $. Since $\post' $ is computable in $\AC^0[p]$, applying it to $x$ and to the block $y_{n-1}$ of the output of circuit $\mathcal{C}$ yields an $\AC^0[p]$-circuit of 
depth $d+c$ and size $s+\poly(n)$ computing $r_6$ with at least the same success probability as $\mathcal C$ on a uniformly random input, where the constant $c>0$ is the depth of the circuit for $\post'$, which is independent of $d$ and $n$. Adjusting $\delta$ to absorb the overhead caused by this reduction, Lemma~\ref{lem:RS} yields the claimed circuit size lower bound.

To prove Claim~\eqref{it:verthree}, we construct an $\AC^0[p]$ verifier and prove its correctness. Given a pair $(x,y)\in\{0,1\}^n\times(\{0,1\}^{m'(n)})^n$ with $y=(y_0,\ldots,y_{n-1})$, the verifier first computes all values $r'_i:=\post'(x_{\le i},y_i)$ for $i\in\{0,\ldots,n-1\}$ in parallel, using $n$ copies of the $\AC^0[p]$-circuit for $\post'$. With the convention $r_{-1}'=0$, the verifier then checks the \emph{ staircase condition }
\begin{align}
r'_j = r'_{j-1}+x_j \bmod{6} \ ,\qquad \textrm{ for all }j\in\{0,\dots,n-1\}\ .\label{eq:staircase}
\end{align}
Each such check involves a constant number of bits and can thus be done by an $\NC^0\subset \AC^0$ circuit. The verifier then accepts if and only if all $n$ checks hold, by taking the AND of their outputs. The verifier is thus an $\AC^0[p]$-circuit.

By induction on $i$, the staircase condition~\eqref{eq:staircase} is equivalent to $ r'_i=r_6(x_{\le i}) $ for all $i\in\{0,\ldots,n-1\}$.
By Definition~\ref{def:verifiableRel}, in particular~\eqref{eq:verrelation}, this is equivalent to $(x,y)\in\mathcal R_n^\ver$. Hence the verifier accepts exactly the pairs in $\mathcal R_n^\ver$.
\end{proof}

We are now ready to complete the proof of Theorem~\ref{thm:First}.

\begin{proof}[Proof of Theorem~\ref{thm:First}]
We apply Lemma~\ref{lem:AC0pverification} and its Corollary~\ref{cor:AC0pver} to the circuit $\mathcal Q$ from Theorem~\ref{thm:quantumupperbound} and the $\AC^0[p]$ postprocessing circuit $\post$ used in the argument leading to Theorem~\ref{thm:firstClassicalLowerbound}, which returns the first heralded candidate (or $0$ if there is none). Whenever $\mathcal Q$ outputs a solution to $\mathcal R^t_{p,n}$, $\post$ returns $r_6(x)$.
Thus Theorem~\ref{thm:quantumupperbound} implies the assumption~\eqref{eq:verassumption}.
With $\mathcal S_{\widetilde n}:=\mathcal S_n^\ver$ and $\mathcal R_{p,\widetilde n}:=\widetilde{\mathcal R}_n^\ver$, this yields the three properties claimed in Theorem~\ref{thm:First} for input lengths $\widetilde n=n N$, where $N=\poly(n)$ is as in Corollary~\ref{cor:AC0pver}.
Uniform samples from $\mathcal S_n^\ver$ can be generated by an $\NC^0$-circuit that takes a uniformly random $x\in\{0,1\}^n$ as input and outputs $x^N$ using fan-out. This map is a bijection onto $\mathcal S_n^\ver$, so the output is uniformly distributed.
Padding with zeros extends these properties to all sufficiently large input lengths (after adjusting the constant $\delta$).
\end{proof}

\section{The second result: noisy, $2D$-local $\QNC^0\not\subseteq \AC^0[2]$}\newcommand{\threetelep}[0]{3\mkern1mu\textrm{\raisebox{0.14ex}{\text{-}}}\!\mathsf{Telep}_n}

In this section, we first prove that the single-qubit gate-teleportation problem~\cite{telep,colossal} is not in $\AC^0[2]$. This establishes a quantum advantage for $1D$-local $\QNC^0$-circuits against $\AC^0[2]$. Then we show that this advantage can be lifted to noisy $\QNC^0$-circuits against $\AC^0[2]$ for $2D$-local architectures using the results from~\cite{telep2026unconditionalquantumadvantagenoisy,harley2026faulttolerantoneshotentanglementgeneration} building on arguments from~\cite{bravyi2020quantum,colossal}. 

We use $\Pauli=\{I,X,Y,Z\}$ and $\Cliff=\Pauli\cdot\{I,H,S,HS,SHS,(HS)^2\}$ to denote the single-qubit Pauli and Clifford groups, respectively, both modulo a global phase. The single-qubit gate-teleportation problem is the relation $\Telep_n\subset \Cliff^n\times\Pauli^n$ defined as follows. Given an input sequence $(C_0,\ldots,C_{n-1})$ of single-qubit Clifford gates, the task is to output a sequence $(P_0,\ldots,P_{n-1})$ of Pauli operators such that
\begin{align}
    \Tr(P_0C_0\cdots P_{n-1}C_{n-1})\neq 0 \ . \label{eq:Telep}
\end{align}

We consider a special case of this problem where each input Clifford is either a fixed order-three Clifford gate or the identity. Conjugation by this gate cyclically permutes the Paulis $X,Y,Z$, up to a phase. To rule out the trivial solution $P=(I,\ldots, I)$, which would otherwise be valid for every input, we append one additional fixed Clifford gate.

\begin{definition}[Order-$3$ single-qubit gate-teleportation problem] \label{def:Telep3}
    Let $A=HS$, so that $A^3\propto I$, and $B=SHS^\dagger$. 
    The relation problem 
    \begin{align}
        \threetelep \subset \{0,1\}^n \times \Pauli^{n+1}
    \end{align}
    is defined as follows. Given an input $x=(x_0,\ldots,x_{n-1})\in \{0,1\}^n$, the task is to output a sequence of Paulis  $P=(P_0,\ldots,P_n)\in\Pauli^{n+1}$ such that
    \begin{align}
        \Tr(P_0 A^{x_0}\cdots P_{n-1} A^{x_{n-1}} P_n B) \not= 0 \ . \label{eq:threeteleptrace}
    \end{align}
    Equivalently,
    \begin{align}
    (x,P)\in\threetelep \qquad\iff\qquad
    \big((A^{x_0},\ldots,A^{x_{n-1}},B),\, P\big)\in \Telep_{n+1} \ .
    \end{align}
\end{definition}

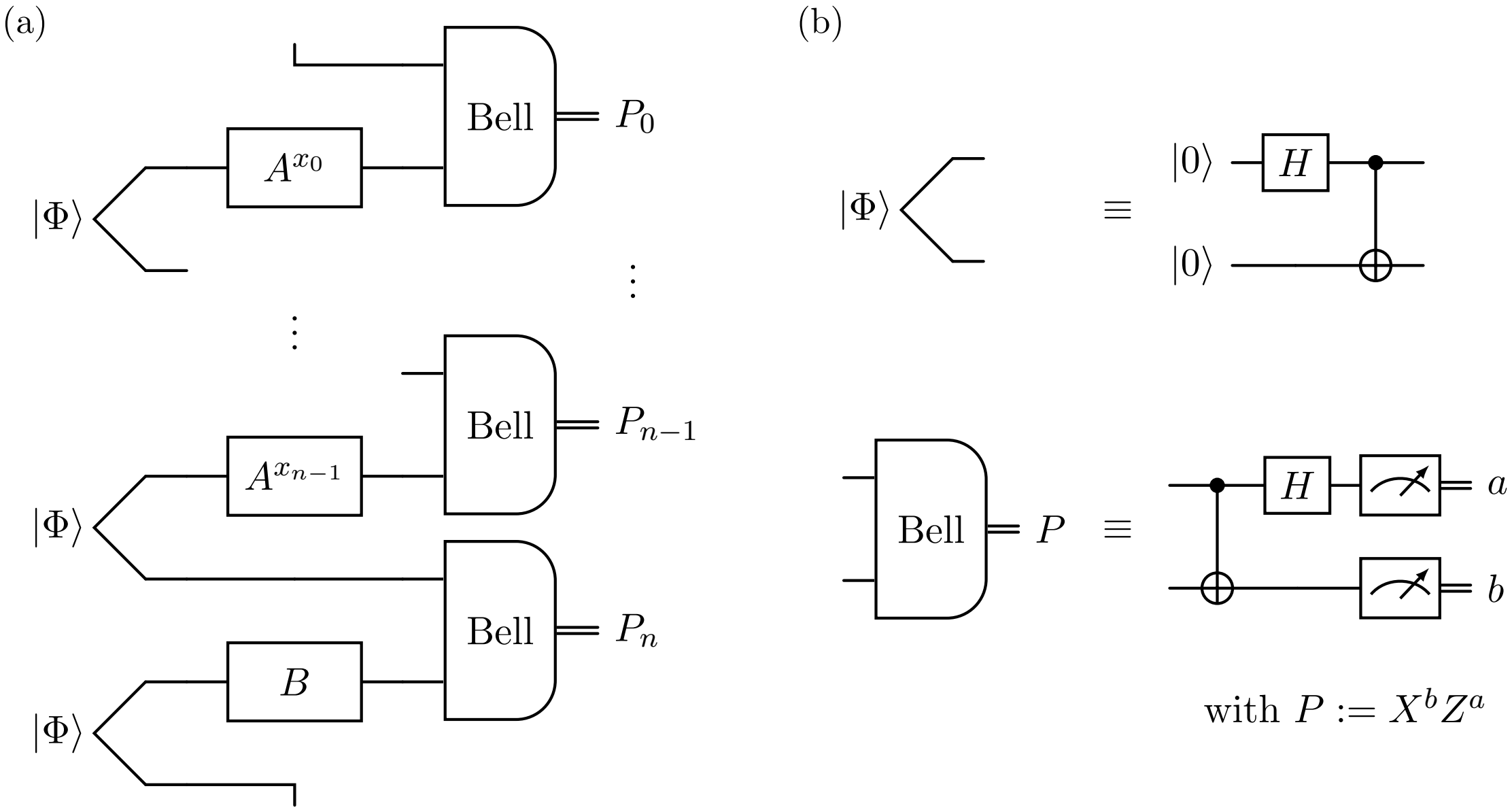
\begin{figure}[!htb]
\newcommand{\bellpair}{\arrow[dd, arrows, to path={-- ++(-0.5cm,-0.5cm) node[left,inner sep=2pt]{$|\Phi\rangle$} -- (\tikztotarget)}]}
\newcommand{\bellmeas}{\gate[3,style=Dbox][1.1cm][0.76cm]{\text{Bell}}}
 \centering
    \captionsetup[subfigure]{justification=raggedright,singlelinecheck=false,skip=0pt}
     \begin{subfigure}[t]{0.48\textwidth}
        \caption{}
        \vspace{-\baselineskip}
        \centering
    \centering \begin{quantikz}[
    column sep=0.4cm,
    row sep={0.5cm,between origins},
    wire types={n,n,n,q,n,n,n,n,n,q,n,q,n,q,n,n,n}
]
    &&&&&& \\
    &&&
    \arrow[
        l, arrows,
        start anchor=center,
        end anchor=center,
        shorten <=0pt,
        shorten >=0pt,
        to path={
            -- (\tikztotarget)
            -- ++(0,0.2cm)
        }
    ]
    & \bellmeas \wire[l][1]{q} && \\
    &&&&& \setwiretype{c} \rstick{$P_0$}
        & \setwiretype{n} \\
    \bellpair
        && \gate[][1.3cm][0.76cm]{A^{x_0}}
        &&& \setwiretype{n} & \\
    &&&&&& \\
    & \setwiretype{q}
        & \setwiretype{n}
        &&& \rstick{$\ \vdots$} & \\
    && \vdots &&&& \\
    &&&& \bellmeas \wire[l][1]{q} && \\
    &&&&& \setwiretype{c} \rstick{$P_{n-1}$}
        & \setwiretype{n} \\
    \bellpair
        && \gate[][1.3cm][0.76cm]{A^{x_{n-1}}}
        &&& \setwiretype{n} & \\
    &&&&&& \\
    &&&& \bellmeas & \setwiretype{n} & \\
    &&&&& \setwiretype{c} \rstick{$P_n$}
        & \setwiretype{n} \\
    \bellpair
        && \gate[][1.3cm][0.76cm]{B}
        &&& \setwiretype{n} & \\
    &&&&&& \\
    & \setwiretype{q}
      \arrow[
          r, arrows,
          start anchor=center,
          end anchor=center,
          shorten <=0pt,
          shorten >=0pt,
          to path={
              -- (\tikztotarget)
              -- ++(0,-0.2cm)
          }
      ]
    & \setwiretype{n} &&&& \\
    &&&&&&
\end{quantikz}
\vspace*{0.1cm}
\end{subfigure} \hfill
\begin{subfigure}[t]{0.48\textwidth}
        \caption{}
        \vspace{0.7cm}\centering
\begin{minipage}[c]{2.75cm}\raggedleft
            \begin{quantikz}[column sep=0.3cm, row sep={0.5cm,between origins}, wire types={q,n,q}]
                \bellpair& \\
       & \\
       &
            \end{quantikz}\hspace*{0.8cm}
        \end{minipage}
        $\; \equiv\; $
        \begin{minipage}[c]{3.75cm}
            \begin{quantikz}[column sep=0.3cm, row sep={1cm,between origins}]
                \lstick{$\ket{0}$}& \gate{H}& \ctrl{1}& \\
                \lstick{$\ket{0}$}&    & \targ{}&
            \end{quantikz}
        \end{minipage}

        \vspace{1.2cm}
\begin{minipage}[c]{2.75cm}\raggedleft
            \begin{quantikz}[column sep=0.3cm, row sep={0.5cm,between origins}, wire types={q,n,q}]
& \bellmeas& \setwiretype{n} \\
&     & \setwiretype{c} \rstick{$P$} \\
&     & \setwiretype{n}
            \end{quantikz}
        \end{minipage}
        $\; \equiv\; $
        \begin{minipage}[c]{3.75cm}
            \begin{quantikz}[column sep=0.3cm, row sep={1cm,between origins}]
& \ctrl{1}& \gate{H}& \meter{}& \setwiretype{c} \rstick{$a$} \\
& \targ{}&    & \meter{}& \setwiretype{c} \rstick{$b$}
            \end{quantikz}
        \end{minipage}
        
        \vspace{0.5cm}
        \hspace*{3.3cm} with $P:=X^{b}Z^{a}$
    \end{subfigure}
     \vspace*{-0.2cm}
    \caption{(a) $1D$-local, classically controlled Clifford circuit solving $\threetelep$ with certainty. The circuit takes as input a bit string $x=(x_0,\ldots,x_{n-1})\in\{0,1\}^n$ and applies the Clifford gates $A^{x_0},\ldots,A^{x_{n-1}},B$, each to one half of its own Bell pair $\ket{\Phi}=2^{-1/2}(\ket{00}+\ket{11})$. It then performs Bell measurements, each on two neighboring qubits from adjacent Bell pairs. The circuit has periodic boundary conditions, so the last pair is adjacent to the first. These measurements produce a sequence of Pauli operators $(P_0,\ldots,P_n)\in\Pauli^{n+1}$. (b)~Both the preparation of the Bell pairs and the Bell measurements can be implemented by the Clifford circuits shown here. }
    \label{fig:3telepcircuit}
\end{figure}

Since $\threetelep$ is a special case of $\Telep_{n+1}$, it can be solved with certainty by a $1D$-local, classically controlled Clifford $\QNC^0$-circuit, i.e., $\threetelep\in \text{($1D$-local $\QNC^0$)}$, see Refs.~\cite{telep,colossal}. For completeness, we illustrate the circuit for $\threetelep$ in Figure~\ref{fig:3telepcircuit}. On input $x\in\{0,1\}^n$, it produces a sequence of Paulis $(P_0,\ldots,P_n)\in\Pauli^{n+1}$ with probability $4^{-(n+1)}\lvert\Tr(P_0A^{x_0}\cdots P_{n-1}A^{x_{n-1}}P_nB)\rvert^2$, which follows from the fact that a Bell measurement with outcome $P$ projects onto the state $(P\otimes I)\Phi$. In particular, every output that has non-zero probability satisfies~\eqref{eq:threeteleptrace}.

\enlargethispage{\baselineskip}
In Sections~\ref{sec:3telepchar2}--\ref{sec:3telepcirclowerbound}, we prove the classical hardness of $\threetelep$ stated in the following theorem, which we extend to noisy, $2D$-local $\QNC^0$-circuits in Section~\ref{sec:noisyqnc0}.
\begin{theorem}[{$1D$-local, Clifford $\QNC^0 \not \subseteq \AC^0[2]$}]\label{thm:threeteleplowerbound} There is a constant $\delta>0$ such that the following holds for every $d\ge 1$ and all sufficiently large $n$. Any $\AC^0[2]$-circuit of depth~$d$ that solves $\threetelep$ with success probability at least $\frac{9}{10}$ over a uniformly random instance in $\{0,1\}^n$ has size at least $\exp(n^{1/(\delta d)})$.
\end{theorem}

We remark that $\threetelep \in \AC^0[3]$, see Section~\ref{sec:3telepchar2}.

\paragraph{Overview of the proof.}
Before turning to the technical details, we give an overview of the proof of Theorem~\ref{thm:threeteleplowerbound}. The proof relies on the polynomial-approximation method of Razborov and Smolensky~\cite{razborov1987lower,smolensky1987algebraic}. Its starting point is Lemma~\ref{lem:polynomialapproximation} from the preliminaries, which states that the output bits of a polynomial-size $\AC^0[2]$-circuit agree simultaneously with low-degree polynomials over $\mathbb{F}_2$ on almost all inputs.
    This reduces the theorem to a question about polynomials: can low-degree polynomials (one for each output Pauli) satisfy the relation $\threetelep$ on all but a small fraction of the inputs? The main technical step is to show that they cannot, as we do in Lemma~\ref{lem:lowdegreefailbound}. More specifically, we prove that polynomials of degree $o(\sqrt{n})$ disagree with $\threetelep$ on a fraction at least $1/8-o(1)$ of the inputs.
    
    The proof, which we give in Sections~\ref{sec:3telepchar2}--\ref{sec:3telepfailurelowdegree}, proceeds in the following steps.
\begin{enumerate}[(i)]
    \item We express the output Paulis as $\mathbb{F}_4$-valued functions of the input~$x$. This allows us to formulate the membership in $\threetelep$  through the indicator functions $\mathsf{succ}(x)$ and $\mathsf{fail}(x)$, representing success and failure, respectively.\label{it:outlineone}
    \item We show that the existence of $t$ linearly independent functions of the form $g \cdot \fail$ implies that there are at least $t$ inputs for which $\mathsf{fail}(x)=1$.\label{it:outlinetwo}
    \item We construct a large family of functions of this form. To prove their linear independence, we use the expression for $\mathsf{fail}(x)$ from~\eqref{it:outlineone} and the low degree of the output polynomials. When the polynomials have degree $o(\sqrt n)$, the family contains at least $t=(1/8-o(1))2^n$ functions. By~\eqref{it:outlinetwo}, $\fail(x)=1$ for at
least $t$ inputs $x$.
\end{enumerate}
In Section~\ref{sec:3telepcirclowerbound}, we combine this bound with Lemma~\ref{lem:polynomialapproximation} to obtain the lower bound on the circuit size.

\subsection{The success and failure indicators}
\label{sec:3telepchar2}

We formulate the membership condition~\eqref{eq:threeteleptrace} for $\threetelep$ as a success or failure indicator function over the field $\mathbb{F}_2$.

We identify $\Pauli$, the single-qubit Pauli group modulo a global phase, with the additive group of the field $\mathbb{F}_4=\{0,1,\alpha,\alpha^2\}$, where $1+1=0$ and $\alpha^2=\alpha+1$, so that $\alpha^3=1$. We regard $\mathbb{F}_2=\{0,1\}$ as
a subfield of $\mathbb{F}_4$. The identification is given by (see, e.g.,~\cite{gottesman2026surviving}) \begin{align}
    I\leftrightarrow 0 \ ,\qquad
    X\leftrightarrow 1\ ,\qquad
    Y\leftrightarrow \alpha\ ,\qquad
    Z\leftrightarrow \alpha^2 \ . \label{eq:pauliF4}
\end{align}
For $u\in\mathbb{F}_4$, we write $P(u)\in\{I,X,Y,Z\}$ for the corresponding Pauli representative.

Conjugation by $A$ cyclically permutes the non-identity Paulis as $X \mapsto Y\mapsto Z\mapsto X$, up to phase, and therefore corresponds to multiplication by $\alpha$.
Thus, for all $u,v\in\mathbb{F}_4$, we have 
\begin{align}
    P(u)P(v)\propto P(u+v)\ ,
    \qquad
    AP(u)A^{-1}\propto P(\alpha u) \ . \label{eq:paulioperations}
\end{align}

We now turn to the relation $\threetelep$. Let $p_0,\ldots, p_n:\{0,1\}^n\to \mathbb{F}_4$ be arbitrary functions labeling the output Paulis. On input $x$, the output is
\begin{align}
    \big(P(p_0(x)),\ldots,P(p_n(x))\big)\in \Pauli^{n+1}  \ .\label{eq:outputpaulifunc}
\end{align}
We now commute the Paulis in~\eqref{eq:threeteleptrace} to the left, through the Cliffords $A^{x_0},\ldots,A^{x_{n-1}}$.
To this end, we define the prefix sums of the gate exponents, for all $j\in\{0,\ldots, n\}$, by
\begin{align}
    r_j:=\sum_{i=0}^{j-1}x_i \in\mathbb{Z}_3 \ , \label{eq:rj}
\end{align}
where the empty sum gives $r_0=0$. We abbreviate $r:=r_n=|x|\bmod{3}$.
Using~\eqref{eq:paulioperations}, we obtain
\begin{align}
    P_0A^{x_0}P_1\cdots A^{x_{n-1}}P_{n}B& \ \propto \  P(\mu(x))A^rB \ ,\qquad \text{ where } \mu(x)=\sum_{j=0}^n \alpha^{r_j} p_j(x) \ .\label{eq:propagation}
\end{align}

The identities $A^3\propto I$, $B^2=I$, and $BAB\propto A^{-1}$
imply $A^rB\propto A^{-r}BA^r$. Thus, by the cyclic property of the trace and~\eqref{eq:paulioperations}, we have
\begin{align}
    \Tr(P(\mu(x))A^rB)
&\propto \Tr(A^rP(\mu(x))A^{-r}B) \\
&\propto \Tr(P(\alpha^r \mu(x))B) \\
&=\Tr(P(\nu(x))B) \ ,\label{eq:algtraceone}
\end{align}
where we set 
\begin{align}
\nu(x):=\alpha^r\mu(x)=\sum_{j=0}^n\alpha^{r+r_j}p_j(x) \ . \label{eq:nu}
\end{align}
Since $B=(Y+Z)/\sqrt{2}$, $P(\alpha)=Y$ and $P(\alpha^2)=Z$, and since the Pauli operators are orthogonal with respect to the Hilbert--Schmidt inner product, we obtain
\begin{align}
    \Tr(P(\nu(x))B)\not = 0 \qquad \iff \qquad  \nu(x)\in\{\alpha,\alpha^2\} \ .
\end{align}

For $a\in\mathbb F_4$, the sum $a+a^2$ equals $1$ if $a\in\{\alpha,\alpha^2\}$, and $0$ otherwise. Hence, by~\eqref{eq:propagation} and~\eqref{eq:algtraceone}, the function
\begin{align}
\begin{matrix}
\mathsf{succ} :& \{0,1\}^{n}&\to& \mathbb{F}_2\subset \mathbb{F}_4\\
& x&\mapsto& \nu(x)+\nu(x)^2 \ 
    \end{matrix}  \label{eq:succ}
\end{align}
is the indicator function of the inputs on which the output, determined by the functions $p_0,\ldots, p_{n}$ through~\eqref{eq:outputpaulifunc}, satisfies the relation $\threetelep$. 
Similarly, we define the failure indicator $\mathsf{fail}: \{0,1\}^n\to\mathbb{F}_2$ by
\begin{align}
\fail(x)&:=1+\mathsf{succ}(x)\\
&=1+\nu(x)+\nu(x)^2  \ .  \label{eq:fail} 
\end{align}

Note that $\threetelep\in\AC^0[3]$. Indeed, recall that $r=|x|\bmod{3}$, which is computable in $\AC^0[3]$. We choose the output functions $p_0(x)=\alpha^{1-r}$ and $p_1=\cdots = p_n = 0$. (The corresponding Paulis are computable from these labels in $\NC^0\subset \AC^0[3]$.) By~\eqref{eq:nu} and since $r_0=0$, we have $\nu(x)=\alpha^r\alpha^{1-r}=\alpha$ and thus $\mathsf{succ}(x)=1$ for every input $x\in\{0,1\}^n$.

We next show that the output fails on a constant fraction of the inputs whenever $p_0,\ldots,p_n$ are polynomials over $\mathbb{F}_4$ of sufficiently low degree.

\subsection{Counting failures by a dimension argument}\label{sec:dimensionargument}
We use a dimension argument to lower bound the number of inputs on which the output fails. 
This follows the argument in Razborov's lower bound for the majority function~\cite[Section~3]{razborov1987lower} (as noted there, the method had already appeared in the literature, e.g., in~\cite{grigorev1985lower}). A similar dimension argument appears in the proof of the shift bound for abelian codes~\cite{FengHollmannXiang}; we give a self-contained proof.

We define the set of inputs on which the output does not satisfy the relation as
\begin{align}
    \Bad := \big\{ x\in \{0,1\}^n ~:~ \fail(x)=1 \big\} \ .
\end{align}

We will lower bound the number of bad inputs using functions of the form $g \cdot \fail$, where $g:\{0,1\}^n\to\mathbb F_4$ is an arbitrary function and the product is taken pointwise.
Note that $ g(x)\cdot\fail(x)=0$ whenever $x \not\in \Bad$ and $g(x)\cdot\fail(x)=g(x)$ otherwise. Since $g$ is arbitrary, its values on $\Bad$ can be chosen freely. Therefore, the functions of the form  $g \cdot \fail$ are exactly the functions that vanish outside $\Bad$: they form a vector space over $\mathbb{F}_4$ of dimension $|\Bad|$. Hence, to show that $|\Bad|\ge t$, it suffices to find $t$ linearly independent functions of this form.

\subsection{Low-degree polynomials fail on a constant fraction of inputs}\label{sec:3telepfailurelowdegree}

\begin{lemma}\label{lem:lowdegreefailbound}
Let $p_0,\ldots,p_{n}:\{0,1\}^n\to\mathbb{F}_4$ be polynomials of degree at most $k$  and let $\mathsf{fail}$ be the failure indicator defined by~\eqref{eq:nu} and~\eqref{eq:fail}. Then
\begin{align}
    \Pr_{x\in\{0,1\}^n} [\mathsf{fail}(x)=1]\ge \frac{1}{8} - \frac{k+1}{\sqrt{n}} \ ,
\end{align}
where $x$ is distributed uniformly.
\end{lemma}

The key idea of the proof is to construct a basis $y_S$ of the $\mathbb{F}_4$-vector space of functions from $\{0,1\}^n$ to $\mathbb{F}_4$,
indexed by the subsets $S\subset\{0,\ldots,n-1\}$, and a large family $\Heavy$ of these subsets such that the functions $y_S \cdot \fail$ with $S\in\Heavy$ are linearly independent.
We achieve this by proving that for each $S\in\Heavy$, the product $y_S\cdot\mathsf{succ}$ is a linear combination of basis elements not indexed by $\Heavy$. Thus the only basis element indexed by $\Heavy$  in $y_S\cdot\fail=y_S+y_S\cdot\mathsf{succ}$ is $y_S$ itself. 
All $y_S\cdot\mathsf{fail}$ with indices $S\in \Heavy$ are therefore linearly independent, and the dimension argument of Section~\ref{sec:dimensionargument} gives $|\Bad|\ge |\Heavy|$. The bound on the failure probability then follows from a lower bound on $|\Heavy|$.

\begin{proof}[Proof of Lemma~\ref{lem:lowdegreefailbound}]

We first rewrite the indicator function $\mathsf{succ}$ from~\eqref{eq:succ} as an explicit sum involving the output polynomials $p_0,\ldots, p_{n}$. To this end, we define, for each $j \in \{0,\ldots, n\}$, the function
$\phi_j:\{0,1\}^n\to\mathbb{F}_4$ by
\begin{align}
    \phi_j(x)
    &:=\alpha^{r+r_j}  
    =\prod_{i< j}\alpha^{-x_i}\,\cdot\,
     \prod_{i\ge j}\alpha^{x_i}\ ,\label{eq:phijcoeff}
\end{align}
so that $\nu(x)=\sum_{j=0}^n\phi_j(x)\, p_j(x)$ by~\eqref{eq:nu}.
The index $j$ acts as a cut of the input sequence: it marks the change of sign in the exponent, from $-x_i$ for $i<j$ to $+x_i$ for $i\ge j$.

Since $\mathbb{F}_4$ has characteristic~$2$, we have for all $a, b\in \mathbb{F}_4$ that $(a+b)^2=a^2+b^2$. Applying this to the sum for $\nu$ yields
\begin{align}
    \mathsf{succ}
    &=\nu+\nu^2\\
    &=\sum_{j=0}^n
      \bigl(\phi_jp_j
      +\phi_j^{-1}p_j^2\bigr)\ ,
    \label{eq:polynomialsucc}
\end{align}
where we used that $\phi_j^2=\phi_j^{-1}$ because $\alpha^3=1$. All operations on functions are taken pointwise. In particular, the signs in the exponents of the factors of $\phi_j(x)^{-1}$ are inverted.

We now partition the positions into three consecutive blocks, $J_1$, $J_2$, $J_3$, whose sizes differ by at most one:
\begin{align}
    J_1&:=
    \big\{0,\ldots,\lfloor {\textstyle \frac{n}{3}}\rfloor-1\big\}\ ,
    &J_2&:= \big\{\lfloor {\textstyle \frac{n}{3}}\rfloor,\ldots,\lfloor {\textstyle \frac{2n}{3}}\rfloor-1 \big\}\ ,
    &J_3&:= \big\{\lfloor {\textstyle \frac{2n}{3}}\rfloor,\ldots,n-1 \big\}\ .
\end{align}
Using these blocks, we define, for every subset $S\subset\{0,\ldots,n-1\}$ of positions, the function
\begin{align}
y_S(x):=\prod_{i\in S \cap J_1} \alpha^{x_i}
     \cdot
\prod_{i\in S \cap J_2} \alpha^{-x_i}
\cdot \prod_{{i\in S \cap J_3}}\alpha^{x_i} \ ,
\label{eq:productbasis}
\end{align}
in which the signs of the exponents alternate from one block to the next, following the pattern ``plus--minus--plus''. By convention, $y_\emptyset(x)=1$ for any $x\in\{0,1\}^n$.

These functions form a basis of the functions from $\{0,1\}^n$ to $\mathbb{F}_4$. This is because each $y_{\{i\}}$ is a non-constant function of the single bit $x_i$, so $1$ and $y_{\{i\}}$ form a basis of the functions of $x_i$. Applying this one bit at a time gives a unique expansion of every function from $\{0,1\}^n$ to $\mathbb{F}_4$ in the products~$y_S$. For the same reason, for every $T\subset\{0,\ldots,n-1\}$, the functions $y_S$ with $S\subset T$ form a basis of the functions that depend only on the input bits indexed by~$T$.

The plus--minus--plus pattern in~\eqref{eq:productbasis} is chosen because of the following cancellation property. For every cut $j\in\{0,\ldots, n\}$ there is at least one block $J\in\{J_1,J_2,J_3\}$, 
such that for each $i\in S\cap J$, the two factors depending on $x_i$ cancel in the product $\phi_j(x)\cdot y_S(x)$. Indeed, we have
\begingroup
\newcommand{\aprod}[2]{\displaystyle\prod_{\mathmakebox[2em]{#1}}\alpha^{#2}}
\newcommand{\jprod}[2]{\aprod{#1}{\mathrlap{#2}\phantom{-2x_i}}}
\begin{align}
&\begin{tikzpicture}[baseline=(g-1-2.base)]
  \matrix (g) [
    matrix of math nodes, ampersand replacement=\&,
    nodes={anchor=base, inner sep=0pt, outer sep=0pt},
    row sep=1.3ex, column sep=.22em,
    column 12/.style={nodes={anchor=base west}}
  ] {
    \phi_j(x)\cdot y_S(x) \& = \&
    \aprod{i<j}{-x_i} \& \cdot \& \aprod{i\ge j}{x_i} \& \cdot \&[1.08em]
    \jprod{i\in S\cap J_1}{x_i}  \& \cdot \&
    \jprod{i\in S\cap J_2}{-x_i} \& \cdot \&
    \jprod{i\in S\cap J_3}{x_i}  \& \\[1.2ex]
    \& = \&
    \aprod{\substack{i<j\\i\notin S}}{-x_i} \& \cdot \&
    \aprod{\substack{i\ge j\\i\notin S}}{x_i} \& \cdot \&
    \jprod{\substack{i\in S\cap J_1\\i\ge j}}{2x_i} \& \cdot \&
    1~~~~~~~ \& \cdot \& \jprod{i\in S\cap J_3}{2x_i}
    \& \text{~~if } j\in J_1\ , \\
    \& \& \& \& \& \&
    1~~~~~~~ \& \cdot \& \jprod{\substack{i\in S\cap J_2\\i<j}}{-2x_i}
    \& \cdot \& \jprod{i\in S\cap J_3}{2x_i}
    \& \text{~~if } j\in J_2\ , \\
    \& \& \& \& \& \&
    1~~~~~~~ \& \cdot \& \jprod{i\in S\cap J_2}{-2x_i}
    \& \cdot \& \jprod{\substack{i\in S\cap J_3\\i\ge j}}{2x_i}
    \& \text{~~otherwise}\ , \\
  };
  \coordinate (top) at ([xshift=-6pt,yshift=6pt]g-2-7.north west);
  \coordinate (mid) at (top |- g-2-2.center);
  \coordinate (bot) at (top |- g-4-11.south);
  \fill ([xshift=4pt]top)
    .. controls +(-3pt,-1pt) and +(0,3pt) .. ([xshift=-.55pt,yshift=-6pt]top)
    -- ([xshift=-.55pt,yshift=6pt]mid)
    .. controls +(0,-3pt) and +(2pt,1pt) .. ([xshift=-4pt]mid)
    .. controls +(2pt,-1pt) and +(0,3pt) .. ([xshift=-.55pt,yshift=-6pt]mid)
    -- ([xshift=-.55pt,yshift=6pt]bot)
    .. controls +(0,-3pt) and +(-3pt,1pt) .. ([xshift=4pt]bot)
    .. controls +(-2pt,1.5pt) and +(0,-3pt) .. ([xshift=.55pt,yshift=6pt]bot)
    -- ([xshift=.55pt,yshift=-6pt]mid)
    .. controls +(0,3pt) and +(2pt,-1pt) .. ([xshift=-2.5pt]mid)
    .. controls +(2pt,1pt) and +(0,-3pt) .. ([xshift=.55pt,yshift=6pt]mid)
    -- ([xshift=.55pt,yshift=-6pt]top)
    .. controls +(0,3pt) and +(-2pt,-1.5pt) .. ([xshift=4pt]top) -- cycle;
\end{tikzpicture}\notag
\end{align}
\endgroup
where $\alpha^{\pm 2x_i}=\alpha^{\mp x_i}$ since $\alpha^3=1$.
For example, when $j\in J_1$, the factors indexed by $S\cap J_2$ cancel, so the product does not depend on the corresponding input bits.

The same reasoning applies to $\phi_j^{-1}\cdot y_S$ and yields
\begingroup
\newcommand{\aprod}[2]{\displaystyle\prod_{\mathmakebox[2em]{#1}}\alpha^{#2}}
\newcommand{\jprod}[2]{\aprod{#1}{\mathrlap{#2}\phantom{-2x_i}}}
\begin{align}
&\begin{tikzpicture}[baseline=(g-1-2.base)]
  \matrix (g) [
    matrix of math nodes, ampersand replacement=\&,
    inner xsep=0pt,
    nodes={anchor=base, inner sep=0pt, outer sep=0pt},
    row sep=1.3ex, column sep=.22em,
    column 12/.style={nodes={anchor=base west}}
  ] {
    \phi_j^{-1}(x)\cdot y_S(x) \& = \&
    \aprod{i<j}{x_i} \& \cdot \& \aprod{i\ge j}{-x_i} \& \cdot \&[1.08em]
    \jprod{i\in S\cap J_1}{x_i}  \& \cdot \&
    \jprod{i\in S\cap J_2}{-x_i} \& \cdot \&
    \jprod{i\in S\cap J_3}{x_i}  \& \\[1.2ex]
    \& = \&
    \aprod{\substack{i<j\\i\notin S}}{x_i} \& \cdot \&
    \aprod{\substack{i\ge j\\i\notin S}}{-x_i} \& \cdot \&
    \jprod{\substack{i\in S\cap J_1\\i<j}}{2x_i} \& \cdot \&
    \jprod{i\in S\cap J_2}{-2x_i} \& \cdot \& 1~~~~~~~
    \& \text{~~if } j\in J_1\ , \\
    \& \& \& \& \& \&
    \jprod{i\in S\cap J_1}{2x_i} \& \cdot \&
    \jprod{\substack{i\in S\cap J_2\\i\ge j}}{-2x_i} \& \cdot \& 1~~~~~~~
    \& \text{~~if } j\in J_2\ , \\
    \& \& \& \& \& \&
    \jprod{i\in S\cap J_1}{2x_i} \& \cdot \& 1~~~~~~~ \& \cdot \&
    \jprod{\substack{i\in S\cap J_3\\i<j}}{2x_i}
    \& \text{~~otherwise\ .} \\
  };
  \coordinate (top) at ([xshift=-6pt,yshift=6pt]g-2-7.north west);
  \coordinate (mid) at (top |- g-2-2.center);
  \coordinate (bot) at (top |- g-4-11.south);
  \fill ([xshift=4pt]top)
    .. controls +(-3pt,-1pt) and +(0,3pt) .. ([xshift=-.55pt,yshift=-6pt]top)
    -- ([xshift=-.55pt,yshift=6pt]mid)
    .. controls +(0,-3pt) and +(2pt,1pt) .. ([xshift=-4pt]mid)
    .. controls +(2pt,-1pt) and +(0,3pt) .. ([xshift=-.55pt,yshift=-6pt]mid)
    -- ([xshift=-.55pt,yshift=6pt]bot)
    .. controls +(0,-3pt) and +(-3pt,1pt) .. ([xshift=4pt]bot)
    .. controls +(-2pt,1.5pt) and +(0,-3pt) .. ([xshift=.55pt,yshift=6pt]bot)
    -- ([xshift=.55pt,yshift=-6pt]mid)
    .. controls +(0,3pt) and +(2pt,-1pt) .. ([xshift=-2.5pt]mid)
    .. controls +(2pt,1pt) and +(0,-3pt) .. ([xshift=.55pt,yshift=6pt]mid)
    -- ([xshift=.55pt,yshift=-6pt]top)
    .. controls +(0,3pt) and +(-2pt,-1.5pt) .. ([xshift=4pt]top) -- cycle;
\end{tikzpicture}\notag
\end{align}
\endgroup

So for both $\phi_j \cdot y_S$ and $\phi_j^{-1}\cdot y_S$, there is always a block $J$ in which all factors indexed by $J \cap S$ have been canceled. The remaining product thus depends on at most $|J\setminus S|$ input bits in that block. 
We now use this cancellation to analyze $y_S\cdot\mathsf{succ}$. By~\eqref{eq:polynomialsucc}, we have
\begin{align}
    y_S\cdot\mathsf{succ}
    &=\sum_{j=0}^{n}\bigl(\phi_j\cdot y_S\cdot p_j+\phi_j^{-1}\cdot y_S\cdot p_j^2\bigr)\ .
\end{align}
The polynomial $p_j$ can depend on all of its input bits, and so can $p_j^2$. But since $p_j$ has degree at most $k$, each of its monomials involves at most $k$ input bits. The same holds for the monomials of $p_j^2$, as squaring creates no cross terms in characteristic two. 
We thus expand $p_j$ and $p_j^2$ into their monomials.
This expresses each of $\phi_j\cdot y_S\cdot p_j$ and $\phi_j^{-1}\cdot y_S\cdot p_j^2$ as a sum in which each term depends on at most $|J\setminus S|+k$ of the input bits indexed by~$J$ (i.e., at most $|J\setminus S|$ from the remaining product and at most $k$ from the monomial).

The product defining $y_S$ contains exactly $|S\cap J|$ factors that correspond to input bits indexed by $J$. We call $S$ \emph{heavy in the block} $J$ if $|S \cap J| >|J\setminus S|+k$, in which case the upper bound from the previous paragraph is strictly smaller than the number of input bits indexed by $J$ on which $y_S$ depends.

As $j$ and the choice between $\phi_j$ and $\phi^{-1}_j$ vary, $J$ can be any of $J_1,J_2,J_3$. We thus define $\Heavy$ as the family of sets that are simultaneously heavy in all three blocks:
\begin{align}
    \Heavy := \Big\{ S\subset \{0,\ldots, n-1\} ~:~ |S\cap J_a| > \frac{|J_a|}{2}+\frac{k}{2} \ \text{ for all } a\in \{1,2,3\} \Big\} \ . \label{eq:Heavy}
\end{align}

We fix $S\in \Heavy$. For each term obtained by expanding $p_j$ and $p_j^2$ in $y_S \cdot \mathsf{succ}$, the cancellation argument above gives a block $J$ in which the term depends on at most $|J\setminus S|+k$ input bits. Since $S$ is heavy in $J$, we have
\begin{align}
    |J\setminus S|+k
    = |J|+k-|S\cap J|
    < \frac{|J|}{2}+\frac{k}{2}\ .
\end{align}
Thus each term depends on fewer than $\frac{|J|}{2}+\frac{k}{2}$ of the input bits indexed by its block $J$.

We now argue that $y_S\cdot \mathsf{succ}$ is a linear combination of basis elements $y_{S'}$ with $S'\not\in\Heavy$. If a function depends on fewer than $\frac{|J|}{2}+\frac{k}{2}$ bits indexed by $J$, its expansion in the $(y_{S'})_{S'}$ basis uses only elements $y_{S'}$ satisfying $|S'\cap J|<\frac{|J|}{2}+\frac{k}{2}$ (see the paragraph after~\eqref{eq:productbasis}). Thus $S'\not\in \Heavy$ by definition. Applying this to each term and summing yields the claim. 

Since $y_S\cdot\fail= y_S+ y_S\cdot\mathsf{succ} $, we have just proven that the expansion includes the basis element $y_S$ and no other element indexed by $\Heavy$. Therefore, the functions $y_S\cdot \fail$ with $S\in\Heavy$ are linearly independent. The dimension argument of Section~\ref{sec:dimensionargument} thus yields $|\Bad|\ge|\Heavy|$.
Consequently, for a uniformly random $x\in \{0,1\}^n$,
\begin{align}
    \Pr_{x\in \{0,1\}^n}[\fail(x)=1]
    &=\frac{|\Bad|}{2^n} \ge\frac{|\Heavy|}{2^n} \ . \label{eq:failBoundHeavy}
\end{align}

It remains to lower bound the size $|\Heavy|$. Let $S\subset\{0,\ldots, n-1\}$ be a uniformly random subset. Then $|\Heavy|/2^n=\Pr_S[S\in\Heavy]$ is the probability that $S$ is heavy in all three blocks $J_1,J_2,J_3$, and we bound this probability.
For each $a\in\{1,2,3\}$, the random variable $Z_a:=|S\cap J_a|$ has the binomial distribution $\mathsf{BIN}(|J_a|,1/2)$, and $Z_1,Z_2,Z_3$ are independent since the blocks are pairwise disjoint. By definition, $S$ is heavy in $J_a$ if and only if $Z_a>|J_a|/2 + k/2$. By symmetry of $Z_a$ around $|J_a|/2$ we have
\begin{align}
    \Pr_{S}[S \text{ is heavy in } J_a]= \frac{1-\varepsilon_a}{2} \ ,  \qquad \text{ where }\ \varepsilon_a:=\Pr \Big[ \Big| Z_a-\frac{|J_a|}{2} \Big| \le \frac{k}{2} \Big ] \ .
\end{align}
Applying Lemma~\ref{lem:binanticoncentration} below with $m=|J_a|\ge \lfloor n/3\rfloor$ and $\tau=k/2$ yields 
\begin{align}
    \varepsilon_a &\le \frac{k+1}{\sqrt{|J_a|+1}} \le \sqrt{3}\,\frac{k+1}{\sqrt{n}}\ .
\end{align}
Independence and the union bound therefore yield
\begin{align}
\Pr_{S}[S \in \Heavy]
&=\prod_{a=1}^3 \frac{1-\varepsilon_a}{2}\\
&\ge \frac{1}{8}\Big(1-\sum_{a=1}^3\varepsilon_a\Big)\\
&\ge \frac{1}{8}-\frac{3\sqrt{3}}{8}\cdot\frac{k+1}{\sqrt{n}}
\ge \frac{1}{8}-\frac{k+1}{\sqrt{n}} \ .
\end{align}
Together with~\eqref{eq:failBoundHeavy} this completes the proof of Lemma~\ref{lem:lowdegreefailbound} up to the binomial anti-concentration bound that we used above and which we prove now.
\end{proof}

\begin{lemma}\label{lem:binanticoncentration}
Let $m\ge 0$ be an integer and let
$Z$ be a random variable with the binomial distribution $\mathsf{BIN}(m, 1/2)$. Then, for every $\tau \ge 0$, we have
\begin{align}
    \Pr\Big[ \Big| Z - \frac{m}{2} \Big| \le \tau \Big ]
    &\le \frac{2\tau+1}{\sqrt{m+1}} \ .
\end{align}
\end{lemma}
\begin{proof} 
The event $|Z-m/2|\le \tau$ means that  $Z \in [m/2-\tau, m/2+\tau]$. This interval contains at most $2\tau+1$ integers. Therefore
\begin{align}
    \Pr\Big[ \Big| Z-\frac{m}{2} \Big| \le \tau \Big ]
& \le (2\tau +1)\max_{i\in\{0,\ldots, m\}}\Pr[Z=i]\\
& = (2\tau +1) 2^{-m}\binom{m}{\lfloor \frac{m}{2}\rfloor}\\
&\le  (2\tau +1)\frac{1}{\sqrt{m + 1}} \ ,
\end{align}
where the last inequality follows by a simple induction over even $m$. This is the claim.
\end{proof}

\subsection{Circuit lower bound}\label{sec:3telepcirclowerbound}

We now invoke the Razborov--Smolensky polynomial-approximation
method~\cite{razborov1987lower,smolensky1987algebraic} to derive a lower bound on the size of any $\AC^0[2]$-circuit solving the $\threetelep$ problem. Specifically, we use the multi-output variant stated in Lemma~\ref{lem:polynomialapproximation}.

Suppose there is an $\AC^0[2]$-circuit $\mathcal C$ of depth $d$ and size $s$ that solves $\threetelep$ with probability at least $\frac{9}{10}$ over a uniformly random input $x\in\{0,1\}^n$. The circuit outputs $n+1$ Paulis, each encoded by two bits, and thus has $m=2(n+1)$ output bits in total. We apply Lemma~\ref{lem:polynomialapproximation} to $\mathcal C$ with parameter $\ell = \lceil \log_2 (100 m s)\rceil$. This yields an $m$-tuple $Q$ of polynomials in $\mathbb{F}_2[x_0,\dots,x_{n-1}]$, each of degree at most $k=\ell^d$, such that
\begin{align}
\Pr_{x\in\{0,1\}^n}[Q(x)\ne\mathcal C(x)]\le s m \cdot 2^{-\ell}
&\le\frac{1}{100} \ ,
\end{align}
where $x$ is uniformly distributed.
Like the output of $\mathcal C$, the tuple $Q$ consists of $n+1$ pairs of polynomials $(p^X_j, p^Z_j)$ over $\mathbb F_2$, one for each output Pauli $P_j=X^{p^X_j}Z^{p^Z_j}$. Each pair forms a single polynomial $p_j=p^X_j+\alpha^2 p^Z_j\in\mathbb F_4[x_0,\dots,x_{n-1}]$ of degree at most $k$. By~\eqref{eq:pauliF4}, we have $P_j\propto P(p_j)$, so the output of $Q$ is of the form~\eqref{eq:outputpaulifunc}.

Since $Q$ and $\mathcal C$ disagree with probability at most $1/100$, the union bound together with the lower bound in~Lemma~\ref{lem:lowdegreefailbound} yields
\begin{align}
  \Pr_{x\in\{0,1\}^n}[(x,\mathcal C(x))\notin\threetelep]
&\ge \Pr_{x\in\{0,1\}^n}[(x,Q(x))\notin\threetelep]-\frac{1}{100} \\
&\ge \frac{1}{8}-\frac{k+1}{\sqrt n}-\frac{1}{100} \ .
\end{align}
By the assumption on the success probability of $\mathcal{C}$, we have
\begin{align}
\frac{k+1}{\sqrt n}
&\ge \frac{1}{8}-\frac{1}{100}-\frac{1}{10}
= \frac{3}{200} \ ,
\end{align}
and therefore $k=\Omega(\sqrt n)$. Since $k=\lceil\log_2(100ms)\rceil^d$, it follows that the size of the circuit $\mathcal C$ is lower bounded by
$s\ge \exp (\Omega(n^{1/(2d)}))$. This completes the proof of Theorem~\ref{thm:threeteleplowerbound}.

\subsection{Extension to noisy, $2D$-local $\QNC^0$-circuits}\label{sec:noisyqnc0}

We now extend the separation in Theorem~\ref{thm:threeteleplowerbound} to noisy, $2D$-local circuits by applying the  fault-tolerance result of Ref.~\cite{telep2026unconditionalquantumadvantagenoisy} (extending~\cite{harley2026faulttolerantoneshotentanglementgeneration,bravyi2020quantum}).

We use the local stochastic noise model of~\cite{gottesman2014faulttolerantquantumcomputationconstant}:
a random Pauli error $E\in \Pauli^{\otimes N}$ is called \emph{local stochastic with strength $p\in[0,1]$} if, for every subset $F$ of the $N$ qubits,
\begin{align}
    \Pr\big[F\subset\supp(E)\big] \le p^{|F|} \ , \label{eq:plocalstochastic}
\end{align}
where $\supp(E)$ is the set of qubits on which $E$ acts non-trivially.
A quantum circuit is subject to local stochastic noise of strength $p$ if such an error acts after the preparation of the initial state, after each layer of gates, and before the measurements.

We rephrase the result of Ref.~\cite{telep2026unconditionalquantumadvantagenoisy} as follows.
\newpage
\begin{theorem}[Fault-tolerance lift in $2D$~\cite{telep2026unconditionalquantumadvantagenoisy}]
\label{thm:lift2d}
Let $\mathcal S_n\subset \{0,1\}^n$ be a set of instances and $\mathcal{R}_n\subset \mathcal S_n \times \{0,1\}^{\poly(n)}$ be a relation problem satisfying the following two conditions.
\begin{enumerate}[(i)]
    \item\label{it:liftassumptionq} There is a uniform $1D$-local constant-depth, polynomial-size, classically controlled Clifford $\QNC^0$-circuit that uses $q(n)\ge n$ qubits and solves $\mathcal R_n$ with certainty on every instance in~$\mathcal S_n$.
    \item\label{it:liftassumptionc} Let $\mathcal{M}$ be a circuit model containing unbounded fan-in AND, OR gates as well as NOT gates (i.e., any extension of $\AC^0$ circuits). 
There exist constants $\eta\in (0,1)$ and $\delta>0$ such that, for every fixed $d\ge 1$ and all sufficiently large $n$, any $\mathcal{M}$-circuit of depth $d$ that solves $\mathcal R_n$ with probability at least $\eta$ over a uniformly random instance from $\mathcal{S}_n$ has size at least $\exp(n^{1/(\delta d)})$.
\end{enumerate}
Then, for every constant $\kappa\in (0,1)$, there are functions $n_i(n),n_o(n) = q(n)\,\poly(\log n)$, a set of instances $\mathcal{S}^{\mathrm{FT}}_n\subset \{0,1\}^{n_i(n)}$, a relation problem $\mathcal{R}_n^{\mathrm{FT}}\subset \mathcal{S}_n^{\mathrm{FT}}\times \{0,1\}^{n_{o}(n)}$, a threshold $p_{\rm th}>0$, and a constant $\gamma>0$ such that the following two properties hold.
\begin{enumerate}[(I)]
    \item  There exists a uniform $2D$-local constant-depth, polynomial-size, classically controlled Clifford $\QNC^0$-circuit that, under any local stochastic Pauli noise of strength at most $p_{\rm th}$, solves ${\mathcal{R}}^{\mathrm{FT}}_n$ with probability at least $\kappa$ on every instance in $\mathcal{S}^{\mathrm{FT}}_n$.
    \item For every $d'\ge 1$ and all sufficiently large $n$, any (possibly nonuniform) $\mathcal M$-circuit of depth $d'$ solving    
$\mathcal{R}_n^{\mathrm{FT}}$ with probability at least $\eta$ over a uniformly random instance from $\mathcal{S}^{\mathrm{FT}}_n$ has size at least $\exp\big(n^{1/(\gamma d')}\big)$.
\end{enumerate}
Moreover, if uniform samples from $\mathcal S_n$ can be generated by an
$\AC^0$-circuit from uniformly random bits, the same holds for
$\mathcal S_n^{\mathrm{FT}}$.
\end{theorem}
The proof of Theorem~\ref{thm:lift2d} follows that of Theorem~1 in Ref.~\cite{telep2026unconditionalquantumadvantagenoisy} verbatim.
The only property of the classical circuit model used in that proof is that it contains unbounded fan-in AND, OR gates as well as NOT gates, as $\mathcal{M}$ does. Finally, uniform samples from $\mathcal S_n^{\mathrm{FT}}$ can be obtained from uniform samples from $\mathcal S_n$ using only fan-out, since each instance in $\mathcal S_n^{\mathrm{FT}}$ consists of copies of the bits of the corresponding instance in $\mathcal S_n$ (with at least one copy of each input bit), and this correspondence is a bijection.

\begin{proof}[Proof of Theorem~\ref{thm:Second}]
We apply Theorem~\ref{thm:lift2d} to $\threetelep$ with instance set $\mathcal S_n=\{0,1\}^n$, with $\AC^0[2]$-circuits as the model $\mathcal M$, and with parameters $\eta=\frac{9}{10}$ and $\kappa=\frac{99}{100}$. The assumption~\eqref{it:liftassumptionq}
is satisfied by the circuit in Figure~\ref{fig:3telepcircuit}, which solves $\threetelep$ with certainty (folding it onto a line and inserting a layer of SWAP gates ensures nearest-neighbor interactions); see also Refs.~\cite{telep,colossal}. The assumption~\eqref{it:liftassumptionc} follows from Theorem~\ref{thm:threeteleplowerbound}. (Absorbing polynomial input-length overhead from the lift into $\delta$ and padding with zeros extends the claim to all sufficiently large input lengths.)
\end{proof}

\section{Conclusion} 
Our first result separates $\QNC^0$ from $\AC^0[p]$, for any prime $p$. The solution is also efficiently verifiable in $\AC^0[p]$. The proof relies on lower bounds for $\MOD_6$ by Razborov and Smolensky. The main novelty is thus the quantum upper bound.

Our second result separates $2D$-local noisy $\QNC^0$-circuits from $\AC^0[2]$-circuits, using the single-qubit teleportation problem of~\cite{telep,colossal} and the fault-tolerance lift of~\cite{telep2026unconditionalquantumadvantagenoisy}. The proof is not a direct reduction but relies on the machinery developed by Razborov and Smolensky. The main technical contribution is this classical lower bound.

Together these results bring unconditional quantum advantage to the limit of known classical lower bounds. Extending these results to stronger models such as $\AC^0[6]$ will require fundamentally new techniques in circuit complexity.

\section*{Acknowledgment}
X.C.R.\ thanks Adam Bene Watts for interesting discussions regarding~\cite{BeneWatts}. X.C.R.\ thanks Pierre McKenzie for comments on the history of circuit lower bounds.
L.C.\ acknowledges funding from the European Research Council under Grant Agreement No.~101001976 (project EQUIPTNT) and from the Munich Quantum Valley, which is supported by the Bavarian state government with funds from the Hightech Agenda Bayern Plus. 
L.C.\ also acknowledges support by JST PRESTO Grant Number JPMJPR23FC, JST CREST Grant Number JPMJCR25I5, JST Moonshot R\&D Grant Number JPMJMS256J, and Faculty Research Funding from Google Quantum AI\@.
We acknowledge funding from the Deutsche Forschungsgemeinschaft (DFG, German Research Foundation)
under Germany’s Excellence Strategy -- EXC-2111–390814868.
This work was funded in part by the Natural Sciences and Engineering Research Council of Canada (NSERC) under Grant No.~RGPIN-2025-05422.
This work was supported in part by free access to OpenAI models provided through the ChatGPT for Academic Researchers program.

\medskip
\noindent
\emph{Note added.---} While we were finalizing this manuscript, the concurrent work~\cite{de2026shallow} by Michael de Oliveira and Min-Hsiu Hsieh appeared on arXiv. It obtains the same complexity-theoretic separation as our first result, $\QNC^0\not\subseteq \AC^0[p]$ with a finite gate set depending on $p$, but without the verifiability aspect. Their construction generalizes the single-qubit teleportation used in our second result. Our verifiable separation was first announced publicly in an abstract submitted on November 23, 2026 for the 2026 Canadian Mathematical Society Winter Meeting and published on their \href{https://www2.cms.math.ca/Events/winter26/abs/mfq}{website} shortly after.

\section*{AI statement}
We used Claude Fable~5, Fable~5.2, and Opus 5.5 (Anthropic) as well as GPT-5.6 Sol, GPT-6 Astra, and GPT-6.2 Astra (OpenAI) at various stages of the research and of the preparation of this manuscript: Those models helped us find and analyze multiple constructions and variants, as well as their proofs, so that we could identify and optimize their most interesting aspects. The core of the results were established with use of GPT-5.6 Sol. While we wrote every proof ourselves to ensure correctness and introduce good notation, those models also assisted us in the writing process --- to revise the exposition, improve clarity and refine language.

\printbibliography[heading=bibintoc]

@article{razborov1987lower,
  title={{Lower bounds on the size of bounded depth circuits over a complete basis with logical addition}},
  author={Alexander A. Razborov},
  journal={Mathematical notes of the Academy of Sciences of the USSR},
  year={1987},
  volume={41},
  pages={333-338}
}

@inproceedings{smolensky1987algebraic,
author = {Roman Smolensky},
title = {{Algebraic Methods in the Theory of Lower Bounds for Boolean Circuit Complexity}},
year = {1987},
isbn = {0897912217},
publisher = {Association for Computing Machinery},
address = {New York, NY, USA},
url = {https://doi.org/10.1145/28395.28404},
doi = {10.1145/28395.28404},
booktitle = {Proceedings of the Nineteenth Annual ACM Symposium on Theory of Computing},
pages = {77–82},
numpages = {6},
location = {New York, New York, USA},
series = {STOC '87}
}

@article{ajtai1983,
title = {{$\Sigma^1_1$}-formulae on finite structures},
author = {Ajtai, Mikl{\'o}s},
journal = {Annals of Pure and Applied Logic},
volume = {24},
number = {1},
pages = {1-48},
year = {1983},
issn = {0168-0072},
doi = {10.1016/0168-0072(83)90038-6},
url = {https://www.sciencedirect.com/science/article/pii/0168007283900386},
}

@article{furst1984parity,
  title={Parity, circuits, and the polynomial-time hierarchy},
  author={Furst, Merrick and Saxe, James B and Sipser, Michael},
  journal={Mathematical systems theory},
  volume={17},
  number={1},
  pages={13--27},
  year={1984},
  publisher={Springer}
}

@inproceedings{hastad1986almost,
  title={Almost optimal lower bounds for small depth circuits},
  author={H{\aa}stad, Johan},
  booktitle={Proceedings of the eighteenth annual ACM symposium on Theory of computing},
  pages={6--20},
  year={1986}
}

@ARTICLE{FengHollmannXiang,
  author={Feng, Tao and Hollmann, Henk D. L. and Xiang, Qing},
  journal={IEEE Transactions on Information Theory}, 
  title={The Shift Bound for Abelian Codes and Generalizations of the Donoho-Stark Uncertainty Principle}, 
  year={2019},
  volume={65},
  number={8},
  pages={4673-4682},
  doi={10.1109/TIT.2019.2906301}}

@techreport{Goldreich2023,
  author      = {Oded Goldreich},
  title       = {On Teaching the Approximation Method for Circuit Lower Bounds},
  institution = {Electronic Colloquium on Computational Complexity},
  number      = {TR23-034},
  year        = {2023},
  url         = {https://eccc.weizmann.ac.il/report/2023/034/}
}

@article{de2026shallow,
  title={Shallow quantum circuits beat prime modular circuits},
  author={de Oliveira, Michael and Hsieh, Min-Hsiu},
  journal={arXiv preprint arXiv:2612.06204},
  year={2026}
}

@article{grigorev1985lower,
	title = {Lower bounds in algebraic computational complexity},
	volume = {29},
	issn = {1573-8795},
	url = {https://doi.org/10.1007/BF02104745},
	doi = {10.1007/BF02104745},
	number = {4},
	journal = {Journal of Soviet Mathematics},
	author = {Grigor'ev, D. Yu.},
	month = may,
	year = {1985},
	pages = {1388--1425},
}

@misc{gottesman2026surviving,
  author = {Gottesman, Daniel},
  title  = {Surviving as a Quantum Computer in a Classical World},
  date   = {2026-03-31},
  note   = {2026 draft},
  url    = {https://www.cs.umd.edu/~dgottesm/QECCbook-2026.pdf}
}

@article{colossal,
	title = {{3D}-local noisy shallow quantum circuits defeat unbounded fan-in classical circuits},
	volume = {17},
	issn = {2041-1723},
	url = {https://doi.org/10.1038/s41467-026-76560-x},
	doi = {10.1038/s41467-026-76560-x},
	number = {1},
	journal = {Nature Communications},
	author = {Caha, Libor and Coiteux-Roy, Xavier and Koenig, Robert},
	month = aug,
	year = {2026},
	pages = {8174},
}

@misc{telep2026unconditionalquantumadvantagenoisy,
      title={Unconditional quantum advantage with noisy planar architectures}, 
      author={Libor Caha and Robert Koenig and Louis Paletta},
      year={2026},
      eprint={2609.40050},
      archivePrefix={arXiv},
      primaryClass={quant-ph},
      url={https://arxiv.org/abs/2609.40050}, 
}

@article{telep,
   title={Single-qubit gate teleportation provides a quantum advantage},
   volume={8},
   ISSN={2521-327X},
   url={http://dx.doi.org/10.22331/q-2024-12-04-1548},
   DOI={10.22331/q-2024-12-04-1548},
   journal={Quantum},
   publisher={Verein zur Forderung des Open Access Publizierens in den Quantenwissenschaften},
   author={Caha, Libor and Coiteux-Roy, Xavier and Koenig, Robert},
   year={2024},
   month=Dec, pages={1548} }

@article{bravyi2018,
author = {Sergey Bravyi  and David Gosset  and Robert König },
title = {Quantum advantage with shallow circuits},
journal = {Science},
volume = {362},
number = {6412},
pages = {308-311},
year = {2018},
doi = {10.1126/science.aar3106},
URL = {https://www.science.org/doi/abs/10.1126/science.aar3106}}

@inproceedings{BeneWatts, author = {Bene Watts, Adam  and Kothari, Robin and Schaeffer, Luke and Tal, Avishay}, title = {Exponential separation between shallow quantum circuits and unbounded fan-in shallow classical circuits}, year = {2019}, isbn = {9781450367059}, publisher = {Association for Computing Machinery}, address = {New York, NY, USA}, url = {https://doi.org/10.1145/3313276.3316404}, doi = {10.1145/3313276.3316404}, booktitle = {Proceedings of the 51st Annual ACM SIGACT Symposium on Theory of Computing}, pages = {515–526}, numpages = {12}, location = {Phoenix, AZ, USA}, series = {STOC 2019} }

@inproceedings{grier2020interactive,
  title={Interactive shallow Clifford circuits: Quantum advantage against NC$^1$ and beyond},
  author={Grier, Daniel and Schaeffer, Luke},
  booktitle={Proceedings of the 52nd Annual ACM SIGACT Symposium on Theory of Computing},
  pages={875--888},
  year={2020}
}

@article{10.1145/3802819,
  title={The power of shallow-depth Toffoli and qudit quantum circuits},
  author={Grilo, Alex and Kashefi, Elham and Markham, Damian and de Oliveira, Michael},
  journal={ACM Transactions on Quantum Computing},
  year={2026},
  publisher={ACM, New York, NY}
}

@misc{grewal2025improvedcircuitlowerbounds,
      title={Improved Circuit Lower Bounds and Quantum-Classical Separations}, 
      author={Sabee Grewal and Vinayak M. Kumar},
      year={2024},
      eprint={2408.16406},
      archivePrefix={arXiv},
      primaryClass={quant-ph},
      url={https://arxiv.org/abs/2408.16406}, 
}

@article{de_oliveira_unconditional_2025,
	title = {Unconditional advantage of noisy qudit quantum circuits over biased threshold circuits in constant depth},
	volume = {16},
	issn = {2041-1723},
	url = {https://doi.org/10.1038/s41467-025-58545-4},
	doi = {10.1038/s41467-025-58545-4},
	number = {1},
	journal = {Nature Communications},
	author = {de Oliveira, Michael and Subramanian, Sathyawageeswar and Mendes, Leandro and Hsieh, Min-Hsiu},
	month = apr,
	year = {2025},
	pages = {3559},
}

@article{bravyi2020quantum,
  title={Quantum advantage with noisy shallow circuits},
  author={Bravyi, Sergey and Gosset, David and K{\"o}nig, Robert and Tomamichel, Marco},
  journal={Nature Physics},
  volume={16},
  number={10},
  pages={1040--1045},
  year={2020},
  publisher={Nature Publishing Group UK London}
}

@misc{harley2026faulttolerantoneshotentanglementgeneration,
      title={Fault-Tolerant One-Shot Entanglement Generation with Constant-Sized Quantum Devices in the Plane}, 
      author={Dylan Harley and Robert Koenig},
      year={2026},
      eprint={2604.05870},
      archivePrefix={arXiv},
      primaryClass={quant-ph},
      url={https://arxiv.org/abs/2604.05870}, 
}

@online{gottesman2014faulttolerantquantumcomputationconstant,
      title={Fault-Tolerant Quantum Computation with Constant Overhead}, 
      author={Daniel Gottesman},
      year={2014},
      eprint={1310.2984},
      archivePrefix={arXiv},
      primaryClass={quant-ph},
      url={https://arxiv.org/abs/1310.2984}, 
}

@misc{grier2026mathsfqac0containsmathsftc0with,
      title={$\mathsf{QAC}^0$ Contains $\mathsf{TC}^0$ (with Many Copies of the Input)}, 
      author={Daniel Grier and Jackson Morris and Kewen Wu},
      year={2026},
      eprint={2601.03243},
      archivePrefix={arXiv},
      primaryClass={cs.CC},
      url={https://arxiv.org/abs/2601.03243}, 
}

@misc{grier2026robustnessqac0,
      title={The Robustness of $\mathsf{QAC}^0$}, 
      author={Daniel Grier and Jackson Morris and Kewen Wu},
      year={2026},
      eprint={2610.02154},
      archivePrefix={arXiv},
      primaryClass={quant-ph},
      url={https://arxiv.org/abs/2610.02154}, 
}
\end{document}